\documentclass[11pt, letterpaper]{article}
\usepackage[margin=1in]{geometry}

\usepackage[utf8]{inputenc}
\usepackage[english]{babel}
\usepackage[T1]{fontenc}
\usepackage{amsmath}
\usepackage{amsthm}
\usepackage{amsfonts}
\usepackage{graphicx,subfig}
\usepackage{float}
\usepackage{pgfplots}
\pgfplotsset{compat=1.14, set layers}
\usepackage{bm}
\usepackage{dsfont}

\usepackage{mathtools}
\usepackage{footmisc}
\usepackage{amssymb}
\usepackage{subfig}
\usepackage{enumitem}
\usepackage{setspace}
\usepackage{caption} 
\usepackage{float}
\usepackage{thm-restate}
\usepackage{xspace,xcolor}
\usepackage{thmtools}
\usepackage{framed}
\usepackage{soul}
\usepackage{algorithm}
\usepackage{todonotes}
\usepackage{tcolorbox}

\usepackage{mdframed}
\usepackage[algo2e,noend,ruled,linesnumbered]{algorithm2e}
\DontPrintSemicolon 

\definecolor{refcolor}{rgb}{0.23, 0.27, 0.29}
\usepackage{hyperref}
\hypersetup{
	unicode=false,          
	colorlinks=true,        
	linkcolor=blue,         
	citecolor=purple,       
	filecolor=magenta,      
	urlcolor=blue           
}
\usepackage[capitalize, nameinlink]{cleveref}

\newtheorem{theorem}{Theorem}[section]
\newtheorem*{theorem*}{Theorem}
\newtheorem{lemma}[theorem]{Lemma}

\newtheorem{corollary}[theorem]{Corollary}
\newtheorem{definition}[theorem]{Definition}

\newtheorem*{fact*}{Fact}
\newtheorem*{result*}{Result}
\newtheorem{result}{Result}

\newtheorem*{lemma*}{Lemma}
\newtheorem*{definition*}{Definition}

\Crefname{paragraph}{Paragraph}{Paragraphs}
\Crefname{observation}{Observation}{Observations}
\Crefname{restatement}{Restatement}{Restatements}
\Crefname{fact}{Fact}{Facts}

\newcommand{\pram}{\textsf{PRAM}\xspace}
\newcommand{\congest}{\textsf{CONGEST}\xspace}
\newcommand{\mpc}{\textsf{MPC}\xspace}

\newcommand{\ncc}{\textsf{NCC}\xspace}

\DeclareMathOperator*{\p}{\mathbb{P}}
\DeclareMathOperator*{\E}{\mathbb{E}}

\newcommand{\eps}{\varepsilon}
\newcommand{\poly}{\operatorname{\text{{\rm poly}}}}

\newcommand{\epsb}{\varepsilon'}
\newcommand{\padL}{\hat{m}}
\newcommand{\padR}{\hat{k}}
	
\begin{document}
\hypersetup{pageanchor=false}
\pagenumbering{gobble}
	
\begin{center}
	\begin{minipage}[H]{15.2cm} 
		
		\begin{center}
		{\huge \bf Sublinear Maximal Matching under Node-Congestion}
		\end{center}
		
		\vspace{5mm}
		
		\begin{flushleft}
			\hspace{13mm}{\large \textbf{Rustam Latypov}\footnotemark[1], Aalto University -- \href{mailto:rustam.latypov@aalto.fi}{\texttt{rustam.latypov@aalto.fi}}} \vspace{1mm}\\
			\hspace{13mm}{\large \textbf{Christoph Lenzen}, Reykjavik University -- \href{mailto:christophlen@ru.is}{\texttt{christophlen@ru.is}}} \vspace{1mm}\\
			\hspace{13mm}{\large \textbf{Jara Uitto}, Aalto University -- \href{mailto:jara.uitto@aalto.fi}{\texttt{jara.uitto@aalto.fi}}} \vspace{1mm}\\
		\end{flushleft}
		\vspace{3mm}
		
		\begin{abstract}
		We study maximal matching in the Node-Capacitated Clique (\ncc) model. In this setting, every node can exchange messages of $O(\log n)$ bits with at most $O(\log n)$ other nodes in every round, where $n$ is the number of nodes in the graph. The natural approach for maximal matching is to iteratively propose to an unmatched neighbor, and if successful, update the graph accordingly. Indeed, most previous approaches have more or less followed this scheme, and it feels unavoidable to use at least one bit per edge, especially to update the graph. However, this approach has the fundamental barrier of $\Omega(\Delta/\log n)$, where $\Delta$ is the maximum degree of the graph. To go below this threshold, a more sophisticated algorithm is required, one where nodes are oblivious to the matched status of their neighbors.
		
		We give an algorithm that avoids maintaining the matching status of a node's neighbors altogether, for nearly regular graphs. For graphs with degrees in the range $[\Delta-\sqrt{\Delta},\Delta]$ our algorithm computes a maximal matching w.h.p.\ using private randomness in $O(\sqrt{\Delta} \cdot \log^{5/2} n)$ rounds. More importantly, we show that maximal matching can be computed using less than one bit of communication per edge on average. Our algorithm works even in the restricted variant of \ncc, where each node is allowed to send and receive only one empty message per round, and in the case of collision all messages are dropped. Our algorithm can be efficiently implemented in the $k$-machine model in $\widetilde O(n/k^2+1)$ rounds for near-regular graphs.
		
		The algorithm is a multi-stage proposal scheme, where nodes propose to different subsets of nodes in a certain order, blindly. The analysis carefully tracks the lower and upper bounds on the number of unmatched neighbors of every node, making sure that the upper bound decreases fast enough, and the width between the lower and upper bounds grows slowly enough.
		\end{abstract}
		
		\end{minipage}
		
	\footnotetext[1]{Supported by the Research Council of Finland (RCF), Grant 371062, and the Ulla Tuominen Foundation.}
	\thispagestyle{empty}
\end{center}

\newpage
\thispagestyle{empty}
\tableofcontents

\clearpage
\pagenumbering{arabic}
\hypersetup{pageanchor=true}

\section{Introduction}\label{sec:introduction}

We study the maximal matching problem, which along with maximal independent set, vertex coloring, and edge coloring, is one of the ``big four'' most central problems in distributed graph algorithms. We give a fast algorithm that works both in the \emph{Node-Capacitated Clique} (\ncc) model~\cite{augustine2019distributed} and the \emph{$k$-machine} model~\cite{klauck2014distributed}. The \ncc model is designed to model overlay networks, where the bandwidth of a player/node scales very slowly with the size of the input graph. The nodes send distinct messages consisting of $O(\log n)$ bits to up to $O(\log n)$ other nodes. A node can receive up to $O(\log n)$ messages. 

In the $k$-machine model, all nodes are assigned independently and uniformly at random to one of $k$ machines. Each pair of machines has a link carrying $\Theta(\operatorname{polylog} n)$ bits per round, and all links can be used in parallel.

Our algorithm does not require all of the communication capabilities of the \ncc model. In fact, in order to describe it, it is enough to consider the following multi-party communication model, that is strictly weaker than \ncc and which we call the \emph{restricted} NCC model. We give the precise model definition in \Cref{sec:preliminaries}. In our setting, there are $n$ players who correspond to the nodes of an unweighted and undirected graph $G$. Their inputs are only their incident edges and their task is to collectively solve some problem on the input graph $G$. 
The players communicate with each other in synchronous rounds in an all-to-all fashion. 
In each round, each player can either send or receive one empty message.
In case of contention, all incoming messages are dropped. 

A classic way to find a maximal matching in a distributed setting is for the nodes to randomly propose to an incident unmatched neighbor and, if there are no conflicts, add the edge to the matching~\cite{israeli1986fast, luby86, alon86}.
Afterwards, the graph is updated by removing the matched edges along with their adjacent edges from the graph, and the process is repeated.
A key challenge in the \ncc model is that the update step is very expensive. Indeed, a na\"{i}ve approach requires $\Omega(\Delta / \log n)$ rounds in a graph with maximum degree $\Delta$. Hence, in order to obtain an algorithm with truly sublinear-in-$\Delta$ complexity, we need to avoid the expensive step.

The authors of~\cite{augustine2019distributed} show that one can go below $\Omega(\Delta)$ rounds in sparse graphs for the maximal independent set and maximal matching problems. For graphs with arboricity $\alpha$, they give an $O((\alpha+\log n)\log n)$-round algorithm for both problems, where arboricity is defined as the minimum number of forests the edges can be partitioned into. Nevertheless, the amount of communication of their algorithm is linear in the number of edges of the input graph and the authors conjecture the following.

\begin{quote}
	\textit{For the MIS problem, for example, it seems that we need to communicate at least 1 bit of information about every edge (typically in order for a node of the edge to learn when the edge is removed from the graph because the other endpoint has joined the MIS).}
\end{quote}

The same intuition holds for maximal matching: To add an edge to the matching, the endpoints should know that they are both still available.
Furthermore, an unmatched node can only stop once all of its neighbors are matched.
It seems unavoidable to communicate at least something about every incident edge to guarantee the stopping condition.

\subsection{Our Contributions}
Our main contribution lies in showing that this intuition is \emph{false} for nearly regular graphs. 
A graph is said to be $d$-regular if all nodes have degree exactly $d$. Nearly regular graphs are such that every degree lies in $[d-D,d]$, where $D$ bounds the difference between the largest and smallest degrees.
We note that (nearly) $d$-regular graphs can be dense and they have arboricity $\alpha=\Theta(d)$, so for them, the \ncc algorithm in~\cite{augustine2019distributed} requires $\Omega(\Delta)$ rounds.

We provide an algorithm for (nearly) $d$-regular graphs where the total amount of communication is truly sublinear in the number of edges of the input graph.
Our algorithm runs in roughly $O(\sqrt{d}) = O(\sqrt{\Delta})$ rounds
and hence, we achieve a quadratic improvement on the previous state-of-the-art.
More importantly, we show that maximal matching can be computed using less than one bit of communication per edge on average when $d = \omega(\log^5 n)$.

\medskip
\begin{tcolorbox}[
	colback=black!4!white,
	colframe=black!50!black,
	boxrule=0.5pt,
	]
	\begin{result}[\Cref{thm:ncc} \& \Cref{cor:private-randomness}]
		A maximal matching of a graph with degrees in $[d-D,d]$ can be computed w.h.p.\ using private randomness in
		\[
		O\big(D\log n+\sqrt d\log^{5/2}n+\log^3n\big)
		\]
		rounds of the restricted \ncc model. When $D=O(\sqrt d)$ and $d=\Omega(\log n)$, the round complexity is $O(\sqrt d \cdot \log^{5/2} n)$.
	\end{result}
\end{tcolorbox}
\medskip

By parallelizing our algorithm and porting it to the $k$-machine model, we achieve an $\widetilde O(n/k^2+1)$ round algorithm when the degrees are in range $[d-\sqrt{d},d]$. This is a substantial improvement over the previous state of the art of $\widetilde O(m/k^2+1)$~\cite{augustine2021efficient}.
\medskip

\begin{tcolorbox}[
	colback=black!4!white,
	colframe=black!50!black,
	boxrule=0.5pt,
	]
	\begin{result}[\Cref{thm:kmachine}]
		A maximal matching of a graph with degrees in $[d-D,d]$ can be computed w.h.p.\ using private randomness in
		\[
		\widetilde O\!\left(\left(1+\frac{D^2}{d}\right)\frac{n}{k^2}+1\right)
		\]
		rounds in the $k$-machine model. When $D=\widetilde O(\sqrt d)$, the round complexity is $\widetilde O(n/k^2+1)$.
	\end{result}
\end{tcolorbox}
\medskip

\subsection{Technical Overview}

We explain the main ideas behind our approach without going too deep into the weeds of error accumulation and concentration bounds. Hence, the following explanations are not formal and omit some factors and constants. We call a node \emph{live} if it has not yet been matched. 

\paragraph{Na\"{i}ve approach without neighborhood updates.}
Let us first consider a proposal approach where we do not update the graph between proposals and see what can go wrong. Suppose that in every iteration, every live node independently becomes a proposer with some constant probability and a listener otherwise. 
A proposer samples a neighbor from its neighborhood without considering which neighbors might already be matched. If the sampled neighbor happens to be a live listener and receives exactly one proposal, it accepts, and the two nodes become matched. Otherwise, the proposer tries again in a later iteration.

The obstacle that arises is that the list of potential neighbors to sample stays the same throughout all iterations, while the actual number of live neighbors decreases. For example, if only one tenth of a node's neighbors are live, a proposal reaches a live listener neighbor with probability at most $1/10$. This ratio deteriorates quickly, and our only option is to perform $\Omega(\Delta)$ iterations or stop this procedure prematurely, before being certain that the current matching is maximal. Continuing from this point seems hopeless, since only a small fraction of every live node's neighbors remain live, and the nodes have no way of sampling them with a constant probability.

\paragraph{Our solution.} We devise a scheme where we divide the neighborhoods of each node into two disjoint parts using shared randomness. The shared randomness can be obtained from private randomness using standard techniques. Initially, nodes only propose to the first part, while the second part remains untouched. Once the first part is depleted and does not yield a high enough matching probability, we switch to the second one. The second part is fresh and untouched, so after making the switch, we essentially reset the sampling list of every node, boosting its later matching probability. 
Actually performing all the required calculations requires extreme care with choosing how to divide the neighborhoods, and how to bound the live neighborhood counts.

Before matching any nodes, we split them into sets $L$ and $R$. Every node joins $R$ with probability $\rho$, and $L\coloneqq V\setminus R$. We refer to $L$ as the working set and $R$ as the reservoir. The intuition is that $L$ is considerably larger than $R$. The split uses shared randomness. Since a node knows the identifiers of its neighbors, it can determine which neighbors belong to each set without any communication via shared randomness. Moreover, all nodes can compute a public estimate on the total number of neighbors in $R$ for each node, which we denote $\padR$. The algorithm has three distinct stages. 

\begin{itemize}
	\item During the oblivious stage, only live nodes in $L$ participate, and they propose only to neighbors in $L$. The nodes in $R$ remain inactive and unaffected by the matchings in this stage. We run this stage until every node has at most $\lambda=\padR/16$ live neighbors in $L$. Recall that $\padR$ is a public estimate on the number of neighbors in $R$. Hence, what this stage achieves is that every node in the graph has roughly $\padR$ neighbors (all live) in $R$, and $\padR/16$ live neighbors in $L$.
	
	\item During the mop-up stage, the remaining live nodes in $L$ propose to neighbors in $R$. In particular, nodes in $R$ only listen to proposals and do not propose themselves. Every proposer has $\padR$ neighbors in $R$ (by construction), whereas every listener in $R$ has at most $\padR/16$ live neighbors in $L$ competing for it. We show that this ratio remains good enough for long enough to match all nodes of $L$ in $O(\log n)$ iterations.
	
	\item Set $R$ now contains all remaining live nodes of the graph. However, not all nodes in $R$ are live, since some nodes are already matched from the mop-up stage. Since the split into $L$ and $R$ was done using shared randomness, all  nodes know which of their neighbors are in $R$. Hence, we have reduced our problem to finding a maximal matching in a partially matched subgraph with maximum degree $\padR$. Live nodes can sample from this considerably smaller list of neighbors in $R$, and a simple proposal algorithm produces a maximal matching in $O(\padR)$ rounds.
\end{itemize}

\paragraph{Bounding live degrees.}
The most involved part of the analysis concerns the oblivious stage. Let $l_x$ be the \emph{live degree} of node $x$, i.e., the number of live neighbors $x$ has in $L$. We maintain bounds $l^-$ and $l^+$ such that $l_x\in[l^-,l^+]$ for every node $x$. We call this interval a \emph{window} and its width $W=l^+-l^-$.

To see why bounding the width is useful, suppose that every live node $u$ gets matched with probability $\kappa l_u$, where $\kappa$ is the same for every node. Now consider a live node $x$ that has live neighbors $u \in N_x$. Node $x$ then loses between $\kappa l^-l_x$ and $\kappa l^+l_x$ live neighbors in expectation, and the new window of $x$ becomes 
\[
\big[l^-(1-\kappa l^+),\;l^+(1-\kappa l^-)\big]~,
\]
and its width is 
\[
l^+(1-\kappa l^-)-l^-(1-\kappa l^+)=l^+-l^-=W~.
\]

The live degrees decrease while the width of the window stays the same. The above calculation is of course not precise, but it gives some intuition. The actual matching probabilities also need to account for concentration, collisions at the listeners, and the fact that not all neighbors of $x$ are proposers. In \Cref{lem:A-step}, we bound proposer and listener probabilities separately and combine them so that the same coefficient $\kappa$ appears in both bounds. With a concentration error $\nu_i$ at each end, the width after the next iteration satisfies
\[
W_{i+1} \leq W_i+2\nu_i~.
\]

Obtaining the concentration error $\nu_i$ requires care, since the events that different neighbors become matched can be highly dependent. To address this, we express the live-degree loss as differences of monotone counts. For example, the number of matched listener neighbors equals the number receiving at least one proposal minus the number receiving at least two. Once the history and the proposer/listener roles are fixed, the proposal indicators are negatively associated (\Cref{def:na}): each proposer selects at most one listener, and different proposers choose independently. Monotone functions of the indicators for distinct listeners preserve this property, so each count satisfies a Chernoff bound (\Cref{thm:chernoff}). A similar decomposition into differences of monotone counts handles matched proposer neighbors.

So what happens is that the live degrees decrease, while the width increases by some additive concentration error in each iteration. In order to bound the final width, we need to add the initial width and the errors from the individual iterations. We need this final width to stay small relative to $\lambda$, the target live degree of the nodes in $L$. Otherwise, a small lower bound $l^-$ would ruin the calculations as there could be some stalled nodes that make very little progress. The final analysis gives the sufficient condition that $\rho d$, which is roughly equal to $\padR$, needs to satisfy: 
\[
\rho d\ge64D+4800\sqrt{d\tau}\left(2+\ln\frac{32}{\rho}\right)+10^4\tau^2,
\qquad \tau=(c+6)\ln n~.
\]

The three terms account for the initial degree spread $[d-D,d]$, the concentration errors, and the last part of the mop-up stage analysis that matches all remaining live nodes in $L$, respectively. We choose the smallest suitable $\rho \in [1/n,1/2]$ to speed up the finishing stage. If no suitable $\rho\le1/2$ exists, it is easy to show that the maximum degree is polylogarithmic in $n$, in which case we don't need any heavy machinery and can just run the na\"{i}ve proposal scheme on the whole graph.

\subsection{Roadmap}
After this section, we go over the related work and preliminaries. Then, in \Cref{sec:alg}, we give the whole algorithm, along with some more high-level intuition. \Cref{sec:tools} is dedicated to introducing the probabilistic tools we will use, mainly related to negatively associated variables. \Cref{sec:split} describes the initial split into sets $L$ and $R$. Through \Cref{sec:oblivious,sec:mopup} we analyze the oblivious and mop-up stages, both organized so that we first build the framework around one arbitrary iteration, and then chain them together for the whole stage. \Cref{sec:main} describes the finishing stage, how we put everything together, how to choose $\rho$ to make everything work, and why we can assume that both $d$ and $D$ are known to the algorithm. This section also contains \Cref{thm:ncc}, stating the main result assuming shared randomness. This assumption is lifted in \Cref{cor:private-randomness} from the appendix. \Cref{sec:kmachine} shows how to implement our algorithm in the $k$-machine model, with a technical link load lemma deferred to \Cref{sec:linkload}.

\subsection{Related Work and Models}
Similarly to \ncc, in the Congested Clique model introduced by  Lotker, Patt-Shamir, Pavlov, and Peleg~\cite{Lotker-Congested-Clique}, we have $n$ interconnected nodes that communicate in synchronous rounds in an all-to-all fashion.
In each round, each node is allowed to send $O(\log n)$ bits over each incident \emph{edge} of the communication graph.
In particular, this allows for $\Omega(n^2)$ bits of communication in each round.
This bandwidth can be used to solve certain problems very efficiently.
For example, MIS and maximal matching can be solved in $O(\log \log n)$ communication rounds~\cite{Ghaffari2018, Behnezhad2019}.
Furthermore, $2$-ruling sets and minimum spanning tree can be found even in a constant number of rounds~\cite{Jurdzinski2018,Nowicki2021,cambusCCruling}.
However, all the aforementioned algorithms heavily rely on the vast communication bandwidth per node.
The \ncc model imposes a communication limit to each node, giving rise to more bandwidth-efficient algorithm design.

The \ncc model has applications to the design of algorithms for large-scale graph processing in the $k$-machine model~\cite{klauck2014distributed}. 
In the $k$-machine model, the input graph is (randomly) partitioned among $k$ interconnected machines such that each machine gets roughly a similar fraction of the graph data.
It is known that an $r$-round \ncc algorithm can be simulated in $\widetilde{O}(nr/k^2)$ rounds in the $k$-machine model.
Via a \pram simulation, Augustine et al.~\cite{augustine2021efficient} obtained a randomized maximal matching algorithm that runs in $\widetilde O(m/k^2)$ rounds, where $m$ is the number of edges in the input graph.

Further, the $k$-machine model is close to the Massively Parallel Computation (\mpc) model first introduced in~\cite{mpc}.
The \mpc model is typically parameterized by the number of machines $M$ and their local space $S$, where local space refers to the amount of data a machine can hold at any time.
The crux of \mpc is that any machine can communicate at most $S$ machine words of size $O(\log n)$ bits in any round.
Hence, \mpc with constant local space is quite close to \ncc. However, there is a crucial difference:
In \ncc, each machine knows all the neighbors of the corresponding node at the beginning of the execution, which is not true in \mpc.
A typical local space parameter for \mpc is $S = n^\delta$, for a constant $0< \delta < 1$, and this is referred to as the \emph{low-space} \mpc.
For graphs of maximum degree $\Delta$, the state-of-the-art for maximal matching is $\widetilde{O}(\sqrt{\log \Delta})$, hiding double logarithmic terms in $n$~\cite{GU19}.

\textbf{Lower bounds.}
On the lower bound side, the work by Assadi, Kol, and Zhang~\cite{assadi2024rounds} shows that one requires $\Omega(\log \log n)$ rounds to find a maximal matching in a shared blackboard model. This model roughly corresponds to a broadcast version of \ncc and is strictly stronger than the model at hand.
However, the gap between the upper and lower bounds is huge.
In Congested Clique and \mpc, the outlook for unconditional lower bounds is dim due to strong connections to circuit lower bounds~\cite{Roughgarden18}.

In the \congest model of distributed message-passing~\cite{peleg00}, the communication is limited so that a node can only send messages to its neighbors determined by the input graph.
The messages are limited to size $O(\log n)$ but a node is allowed to communicate with all of its neighbors in every round.
In this model, a very recent result shows that finding a maximal matching takes $\Omega(\sqrt{\log n})$ rounds~\cite{Khoury2025}.

Unfortunately, these lower bounds as such are very sensitive to the locality of the message-passing and do not extend to the all-to-all communication models.
However, under certain restrictions, the above bound can be extended to the corresponding conditional $\Omega(\log \log n)$-round lower bounds in the low-space \mpc model~\cite{Ghaffari2019, componentstable}.

\section{Preliminaries}\label{sec:preliminaries}
We define a restrictive version of the Node-Capacitated Clique (\ncc) that is sufficient to run our protocols as follows. Given a clique on a set of nodes $V$ with unique identifiers, each node knows all identifiers. Hence, w.l.o.g.\ we assume that the identifiers are $V=\{1,\dots,n\}$. In each round, each node can either send a single empty message to a single node or no message at all. If exactly one node $v$ decided to send a message to node $w$ and $w$ sent no message itself, $w$ learns the content and sender $v$ of the message. In all other cases, $w$ receives nothing. In particular, it cannot distinguish between no node contacting it and two or more nodes contacting it.

Consider a simple input graph $G=(V,E)$ such that each node $v$ initially knows its neighborhood $N_v:=\{w\in V\,|\,\{v,w\}\in E\}$. In particular, node $v$ knows the IDs of all of its neighbors. The goal for $v$ is to compute its share of the output. In this work, we consider the task of finding a maximal matching, so each node $v$ needs to determine $o_v\in N_v\cup \{\bot\}$ such that for all $v\in V$ the following properties hold: 
\begin{itemize}
	\item[] \textbf{Matching:} $o_v=w \Leftrightarrow o_w=v$ for $(v,w)\in E$; and
	\item[] \textbf{Maximality:} $o_v=\bot \Rightarrow \forall w\in N_v\colon o_w\neq \bot$~.
\end{itemize}

We consider randomized algorithms that succeed with high probability (w.h.p.). That is, each node is given a sufficiently long string of independent, unbiased random bits as input, and the output must satisfy the above properties with probability at least $1-1/n^c$ for a constant $c>0$ that can be chosen at will. For convenience, we will assume that shared randomness is available when describing our algorithm. It is used only in the initial part of the algorithm called the \emph{initial split}. Later, in \Cref{cor:private-randomness}, we remove this assumption and show that private randomness suffices while preserving the asymptotic round complexity and the high-probability guarantee.

Throughout the analysis, every degree lies in $[d-D,d]$, where $0\le D\le d\le n-1$. We assume $d$ and $D$ to be integers, and that both values are known to all nodes. At the end of \Cref{sec:main}, we argue that if they are not known in advance, they can also be aggregated in $\poly(\log n)$ rounds, which is negligible. 

Local computation is unrestricted. In particular, all nodes can compute the same sequence of degree bounds from the public parameters, which they will use to determine the number of iterations within each stage. We use $\log(\cdot)$ for base-two logarithms and $\ln(\cdot)$ for natural logarithms. The random choices of different nodes and iterations are independent. They are also independent of the shared randomness used for the initial split.

\section{The Algorithm}\label{sec:alg}

The algorithm begins by splitting the nodes into two disjoint sets $L$ and $R$. Set $L$ can be thought of as the working set and set $R$ as the reservoir. Each node joins set $R$ with probability $\rho \in (0,1/2]$, and $L$ is then defined as $L \coloneqq V \setminus R$. One should imagine that the working set $L$ is much larger than the reservoir set $R$. During the algorithm some nodes will get matched, after which they take no further part in the algorithm. All nodes that have not been matched so far are considered \emph{live}.

Splitting nodes into sets $R$ and $L$ is done via shared randomness, so in addition to knowing which set a node itself belongs to, it also knows which set its neighbors belong to, by simply knowing the IDs of its neighbors and the shared random string. Crucially, during the algorithm, a node never learns which of its neighbors become matched, unless it becomes matched to it. This distinction is useful to keep in mind: membership in $R$ and $L$ is public and permanent, whereas being matched or being live is private and evolves throughout the algorithm. Next, we introduce \emph{padded sampling}. The goal here is to make the probability for sampling a particular neighbor, out of a certain subset of neighbors, equal for every node, even when their neighborhood sizes differ. In order to do this in practice, we will need to derive appropriate upper bounds, which we will do in \Cref{lem:split}.

\begin{definition}[Padded sampling]\label{def:padding}
Consider a node $u$, a set $A \subseteq N_u$, and some integer $M \geq \max\{|A|,1\}$. We say that $u$ samples a neighbor $w \in A$ padded with $M$ if $u$ draws $j \in \{1,\dots,M\}$ uniformly at random and selects the neighbor in $A$ with the $j$-th smallest identifier if $j \leq |A|$, and sets $w = \bot$ otherwise. Hence, every neighbor in $A$ is selected with probability exactly $1/M$ and with probability $(M-|A|)/M$, $j> |A|$ and hence $w = \bot$.
\end{definition}

As an example, consider a node $u$ with $A \subseteq N_u$ such that $A$ consists of $5$ neighbors and $M=9$. When node $u$ samples a neighbor from $A$ padded with $M$, each neighbor in $A$ is selected with probability $1/9$. For another node $w$ with $B \subseteq N_w$ such that $|B|=8$, each neighbor in $B$ is selected with the same probability $1/9$.

The algorithm will consist of three different matching stages, each consisting of iterations. The iterations of different stages will have separate rules; however, all iterations will adhere to the following general framework.

In every iteration there is a set of \emph{proposers} and \emph{listeners}. All iterations consist of two communication rounds.  In the first round, every proposer proposes to at most one neighbor; a proposal can be an empty message. In the second round, every listener responds to at most one proposer; the response can also be an empty message. If a listener $w$ receives exactly one proposal (say from $u$), it accepts the proposal by sending $u$ a confirmation. This results in the corresponding nodes setting $o_w=u$ and $o_u=w$. If multiple proposers propose to the same listener, we have a collision and no proposal reaches said listener. Only listeners can accept a proposal. A proposer does not listen in the first round, even if its padded sample is $\bot$. Since proposers propose to at most one neighbor, they can only receive one confirmation in the second round. Hence, the second round is collision free. 

The iterations of the different stages are as follows. Recall that $\padR$ is a public estimate on the number of neighbors in $R$. Similarly, we denote with $\padL$ the public estimate on the number of neighbors in $L$.

\begin{itemize}
\item Oblivious iteration. In the first round, every live node $u \in L$ independently becomes a \emph{proposer} with probability $\eps \in (0,1)$ and a \emph{listener} otherwise. Each proposer $u$ samples a neighbor $w \in N_u \cap L$ padded with $\hat{m}$, and proposes to $w$ if the sample is not $\bot$. Otherwise, $u$ does nothing. In the second round, the listeners respond.
\item Mop-up iteration. In the first round, every live node $u\in L$ samples a neighbor from $N_u\cap R$ padded with $\padR$, and proposes if the sample is not $\bot$. The live nodes of $R$ are the listeners. In the second round, the listeners respond.
\item Finishing iteration. In the first round, every live node $u \in R$ independently becomes a \emph{proposer} with probability $1/2$ and a \emph{listener} otherwise. Each proposer $u$ samples a neighbor $w \in N_u \cap R$ padded with $\padR$, and proposes to $w$ if the sample is not $\bot$. Otherwise, $u$ does nothing. In the second round, the listeners respond.
\end{itemize}

At a high level, oblivious iterations create matches only within $L$ until the degree drops sufficiently. Then, mop-up iterations create matches only between the two partitions $L$ and $R$, until all of the nodes in $L$ are matched. The finishing stage produces a maximal matching among the remaining live nodes, all of which are in $R$.

\begin{algorithm2e}[ht] 
\caption{Maximal matching in a graph with degrees in $[d-D,d]$ in restricted \ncc. \label{alg:main}}
\KwIn{Public $n,d,D,\tau,\rho,c,\eps,\epsb$; each node $v$ knows $N_v$.}
Every node $v$ sets $o_v\coloneqq\bot$\;
Use the shared randomness to join either $R$ or $L$\;
Compute $\padL,\padR,\lambda$ from \eqref{eq:padding} and $K$ from \Cref{def:A-env}\;
Run $K$ oblivious iterations\;
Run $J\coloneqq\lceil\log_{3/2}n\rceil+\lceil3\tau/2\rceil$ mop-up iterations\;
Run $\lceil8\padR\tau\rceil$ finishing iterations on $R$\;
\Return{$o_v$ at every node $v$}
\end{algorithm2e}

The algorithm is presented in \Cref{alg:main}. If the degrees are small to begin with, we simply run the finishing iterations directly on the input graph. As discussed earlier, the input values can be assumed to be public, because they can also be computed in a negligible number of communication rounds. The initial split into $L$ and $R$ uses shared randomness, which can be replaced by private randomness using a negligible number of communication rounds and increasing the failure probability by an insignificant amount. The \emph{padding values} $\padL$ and $\padR$, the target threshold degree $\lambda$, and iteration counts $K$ and $J$ depend only on public parameters and can be computed locally. In particular, nodes do not need to communicate with their neighbors to determine when to switch between different stages (oblivious, mop-up, and finishing). 

\paragraph{How many iterations are needed?}

The lengths of all three stages are fixed before communication starts. For the choices $\eps=1/8$ and $\epsb=1/16$, and provided certain conditions hold, we will show
\begin{align*}
	K&\le\frac{\padL}{\eps\lambda}+1\le\frac{257}{\rho} = O(\sqrt{d})\\
	J&=\left\lceil\log_{3/2}n\right\rceil
	+\left\lceil\frac{3\tau}{2}\right\rceil=O(\log n) \\
	\lceil8\padR\tau\rceil &
	=O\big(D\log n+\sqrt d\log^{5/2}n+\log^3n\big)~,
\end{align*}
where $\lambda=\epsb\padR$ and $\tau=(c+6)\ln n$. The stage requiring the most rounds is the finishing stage, followed by the oblivious stage and then the mop-up stage. Note again that nodes compute the number of iterations in advance, and switch between stages without communicating with their neighbors.

The two bounds $K$ and $J$ are results of different rates of progress. For the oblivious stage, we show that the reciprocal of the live-degree upper bound for all nodes increases by at least $\eps/\padL$ per iteration, giving the bound on $K$. The mop-up stage analysis will be divided into two parts. First, we show that each iteration reduces the live-degree upper bound to at most two thirds of its previous value until it reaches $256\tau$, resulting in the first part of the runtime. Then, we ensure that in each remaining iteration, a node in $L$ gets matched with probability at least $1/2$, resulting in the second part of the runtime. The number of finishing iterations follows from a na\"{i}ve proposal scheme that takes time roughly linear in the number of $R$ neighbors every node has. 

\section{Tools}\label{sec:tools}
In order to derive our probabilistic bounds, we will make use of Chernoff bounds. These do not only apply to sums of independent random variables, but more generally to sums of negatively associated random variables.

\begin{definition}[Negative Association~\cite{dubhashi1996balls}]\label{def:na}
	Let $\textbf{X}:=\{X_1, \ldots, X_k\}$ be a set of random variables. We say that the random variables in $\textbf{X}$ are negatively associated if for any two disjoint index sets, $I,J\subseteq [k]$, we have 
	\[
	\E[f(X_i, i\in I) g(X_j, j\in J)]
	\leq \E[f(X_i, i\in I)]\E[g(X_j,j\in J)]
	\]
	if $f:\mathsf{R}^{\lvert I \rvert} \to \mathsf{R}$ and $g:\mathsf{R}^{\lvert J \rvert} \to \mathsf{R}$ are both non-decreasing or if they are both non-increasing.
\end{definition}
An immediate consequence of this definition is the following.
\begin{lemma}[\cite{dubhashi1996balls}]\label{lem:inc-na}
	A set of random variables given as all non-decreasing (or all non-increasing) functions of disjoint subsets of a set of negatively associated random variables is itself negatively associated. 
\end{lemma}
Together with the following two other key lemmas, this implies that the bin loads (or monotone functions thereof) in balls-into-bins experiments are negatively associated.
\begin{lemma}[\cite{joag1983negative}]\label{lem:ind-na}
	If $X_1,\ldots, X_k$ are independent, they are negatively associated.   
\end{lemma}

\begin{lemma}[\cite{dubhashi1996balls}]\label{lem:01-na}
	If $X_1,\ldots, X_k$ are 0-1 random variables with $\sum_{i=1}^k X_i \leq 1$, they are negatively associated. 
\end{lemma}

We will use the following standard Chernoff bounds for sums of negatively associated variables.

\begin{theorem}[\cite{mitzenmacher2005probability,dubhashi1996balls}]\label{thm:chernoff}
	Suppose that $X_1,...,X_k$ are negatively associated $0$--$1$ random variables and let $X:=\sum_{i=1}^k X_i$. Then
	\begin{equation*}
		\p[|X-\E[X]|>\delta \E[X]]\le 2e^{-\delta^2\E[X]/3}
	\end{equation*}
	for $0\le \delta\le 1$, and
	\begin{equation*}
		\p[X>(1+\delta)\E[X]]\le e^{-\delta\E[X]/3}
	\end{equation*}
	for all $\delta\ge 1$.
\end{theorem}

\begin{theorem}[Our Concentration] \label{lem:concentration}
	Let $X$ be a sum of negatively associated $0$--$1$ random variables with $\E[X] = \mu$. Let $\tau = (c+6) \ln n$ and $\nu(\mu) = \sqrt{3\mu \tau} + 3\tau$. Then
	\begin{align*}
		\p[|X-\mu|>\nu(\mu)] \leq 2e^{-\tau}~.
	\end{align*}
\end{theorem}
\begin{proof}
	If $\mu=0$, then $X=0$ with probability 1 and there is nothing to prove. We may therefore assume that $\mu>0$. If $\mu \geq 3\tau$, we apply the first bound of \Cref{thm:chernoff} with $\delta=\sqrt{3\tau / \mu} \leq 1$, resulting in deviation
	$$
	\delta \E[X] = \sqrt{3\tau \mu} \leq \nu(\mu)
	$$
	and probability 
	$$
	2e^{-\delta^2\mu/3} = 2e^{-\tau}~.
	$$
	If $0 < \mu < 3\tau$, we apply the second bound of \Cref{thm:chernoff} with $\delta = 3\tau/\mu > 1$, resulting in 
	$$
	\p[X - \mu> 3\tau] \leq e^{-\delta\mu/3} = e^{-\tau} \leq 2e^{-\tau} ~.
	$$
	This proves the statement, since $3\tau \leq \nu(\mu)$ and 
	\begin{align*}
		X \geq 0 &> \mu - 3\tau \\
		X - \mu &> -3\tau \\
		\mu - X &< 3\tau~,
	\end{align*}
	so $\mu - X > 3\tau$ never occurs.
\end{proof}

\begin{corollary}[Using an upper bound on the expectation]\label{lem:dev}
Let $X$ be a sum of negatively associated $0$--$1$ random variables with $\E[X]\le\mu$. Then
\[
\p\big[|X-\E[X]|>\nu(\mu)\big]\le2e^{-\tau}~.~
\]
\end{corollary}
\begin{proof}
Apply \Cref{lem:concentration} with the actual expectation $\E[X]$. The function $\nu$ is non-decreasing, so replacing $\nu(\E[X])$ by the larger threshold $\nu(\mu)$ can only decrease the probability of the event.
\end{proof}

This form is useful because during our algorithm nodes do not know the actual live degrees, but instead know only an upper bound. We also use one further closure property of negative association.

\begin{lemma}\label{lem:na-union}
If two families are negatively associated and the families are independent of each other, their union is negatively associated. The same holds for any finite number of independent families~\cite{joag1983negative,dubhashi1996balls}.
\end{lemma}

In our applications, the indicators describing the choice of one proposer sum to at most one. They are therefore negatively associated by \Cref{lem:01-na}. Different proposers choose independently, so \Cref{lem:na-union} combines their indicators into a single negatively associated family. Finally, \Cref{lem:inc-na} allows us to count which listeners receive at least one or at least two proposals. We will give this construction explicitly when it is first needed.

For the w.h.p. guarantees in this paper, let $c$ be a constant and define
\begin{align*}
	\tau &\coloneqq (c+6) \ln n \\
	\nu(\mu) &\coloneqq \sqrt{3\mu \tau} + 3\tau~.
\end{align*}
We will derive our results so that the probability of failure will always be some multiple of \(ne^{-\tau}\).

\section{The Initial Split} \label{sec:split}

Consider the initial split of nodes into sets $L$ and $R$. Every node joins set $R$ with probability $\rho \in (0,1/2]$, and $L$ is then defined as $L \coloneqq V \setminus R$. Let us prove w.h.p. degree bounds on the number of neighbors every node has in $L$ and $R$. Recall that the input graph is simple and undirected, and every degree lies in $[d-D,d]$. We assume $0\le D\le d\le n-1$, and assume that $d$ and $D$ are known to all nodes. 

\begin{lemma}[Splitting]\label{lem:split}
	With probability at least $1-2ne^{-\tau}$, every node $x\in V$ satisfies
	\begin{align*}
		(1-\rho)(d-D)-\nu(\rho d) \le &|N_x\cap L|\le (1-\rho)d+\nu(\rho d) \\
		\rho(d-D)-\nu(\rho d) \le &|N_x\cap R|\le \rho d+\nu(\rho d)~.
	\end{align*}

\end{lemma}
\begin{proof}
	Fix a node $x$ and write $d_x=|N_x|$. The number $|N_x\cap R|$ is simply a sum of $d_x$ independent indicators, each with expectation $\rho$. Its expectation is then bounded by
	$$
	\rho (d-D) \leq \rho d_x\le\rho d~.
	$$
	Similarly, the expectation of $|N_x\cap L|$ is bounded by
	$$
	(1-\rho) (d-D) \leq (1-\rho) d_x\le (1-\rho)  d~.
	$$
	By \Cref{lem:dev}, the value of $|N_x\cap R|$ deviates from its expectation by at most $\nu(\rho d_x) \leq \nu(\rho d)$ with probability $1-2e^{-\tau}$, proving the statement for $R$. Because every node in $R$ is a node that is not present in $L$, the event above bounds the deviation in $L$, proving the statement for $L$. Taking a union bound over the $n$ choices of $x$ proves both statements simultaneously.
\end{proof}

For the remainder of the algorithm, we will condition on \Cref{lem:split}. The split into $L$ and $R$ is independent of all later random choices. Initially every node is live, so the degree bounds in \Cref{lem:split} are valid bounds for live degrees into $L$. 

\section{The Oblivious Stage}\label{sec:oblivious}

Next, we define three public parameters that all nodes know, in order to make our sampling scheme work. We define
\begin{equation}\label{eq:padding}
	\padL\coloneqq\left\lceil(1-\rho)d+\nu(\rho d)\right\rceil,
	\qquad
	\padR\coloneqq\left\lceil\rho d+\nu(\rho d)\right\rceil,
	\qquad
	\lambda\coloneqq\epsb\padR~,
\end{equation}

where $\padL$ and $\padR$ are derived directly from \Cref{lem:split}, and represent the integer upper bound on the number of live neighbors in $L$, and the integer upper bound on the number of live neighbors in $R$, respectively. The parameter $\lambda$ is the target live degree at the end of the oblivious stage and $\epsb$ will be some constant.

\subsection{Single Iteration}\label{sec:proposal}

We first analyze one iteration. During the analysis, it is useful to bear in mind that for a match to occur, two events need to happen: a live proposer must succeed in selecting a live listener and there must be no collisions at that listener. We express the selection probability using a function $\phi$ for generality, while in the stage-wide analysis we will use the constant function $\phi=1/\padL$.

In every iteration, every live node in $L$ becomes a proposer independently with probability $\eps$ and a listener otherwise. Every proposer hopes to sample one live listener among its neighbors and every listener that is selected by exactly one proposer will become matched to it. Let $S \subseteq L$ be the set of live nodes in $L$ at the start of an iteration and for any node $x \in V$, define
\begin{align*}
	l_x \coloneqq |N_x \cap S| \qquad \text{and} \qquad l'_x \coloneqq \text{the same quantity at the end of said iteration}~. 
\end{align*}

For the following analysis, we define \emph{$\phi$-uniformity}. We define it as a general function because we want the analysis of an oblivious iteration to work with any $\phi$-uniform function. For the \ncc algorithm, this might seem overly complicated, since the function will simply be $\phi = 1/\hat{m}$. However, this will be very convenient later on in the $k$-machine analysis, which will use a more complicated $\phi$-uniform function, and where we would like to reuse the \ncc analysis as much as possible.

For a function $\phi:(0,\infty) \rightarrow [0,1]$, we call an iteration $\phi$-uniform if, conditioned on the proposer/listener roles, the proposers sample independently of each other, and each proposer $u$ selects a live listener $w \in N_u$ with probability exactly $\phi(h_u)$, where $h_u$ is the total number of live listeners in $N_u$. We additionally require, on the range of listener counts used in the iteration, that 
\begin{equation} 
	\phi~\text{is non-increasing} \qquad \text{and} \qquad h \phi(h)~\text{is non-decreasing and at most 1}~. \label{eq:uniform}
\end{equation}

The interpretation of the former is that the more live listeners a proposer has in its neighborhood, the more unlikely it becomes to select an individual one. The interpretation of the latter is that a proposer with $h$ live listeners in its neighborhood selects one with probability $h \phi(h)$, which we allow to only grow with $h$ until reaching probability 1.

The oblivious iterations of the \ncc algorithm that we will analyze next are $\phi$-uniform, since $\phi = 1/\hat{m}$ for any neighbor. Hence, $\phi$ is non-increasing, and clearly $h\phi$ is non-decreasing and at most 1 since $\hat{m}$ is defined so that $l_x \leq |N_x \cap L| \leq \hat{m}$.

At the start of an iteration, let $[l^-,l^+]$ be a \emph{window} so that $l_x \in [l^-,l^+]$ holds for every node $x \in V$, including nodes that are already matched. The endpoints of this interval do not need to be exact, but rather lower and upper bounds. We call $W=l^+-l^-$ the \emph{width} of a window, and hence every node's live neighbor count can differ by at most $W$.

We split the quantity $l_x$ further into $g_x$ and $h_x$, which denote the numbers of live proposer and live listener neighbors of $x$, respectively. Since every live node takes exactly one role, it holds that $l_x=g_x+h_x$. Since every live node becomes a proposer with probability $\eps$,
\begin{align*}
	\E[g_x]=\eps l_x \qquad \text{and} \qquad \E[h_x]=(1-\eps)l_x~.
\end{align*}

Since every extra proposer means one fewer listener, we can write
\begin{align*}
	g_x &= \eps l_x + \delta_x \\
	h_x &= (1-\eps)l_x - \delta_x~,
\end{align*}
where $\delta_x$ denotes the actual deviation from the expectation. Let $\nu_1\coloneqq\nu(\eps l^+)$. Since $\E[g_x]=\eps l_x$, and $\nu(\eps l_x) \leq \nu(\eps l^+) = \nu_1$, for any node $x$, we can bound $|\delta_x|\leq \nu_1$ by
\begin{align*}
	\p[|g_x - \E[g_x]| > \nu_1] \leq 2 e^{-\tau}~,
\end{align*}
from \Cref{lem:dev}. This bound holds for all nodes in the graph simultaneously by a simple union bound, resulting in failure probability $2ne^{-\tau}$. Hence, we can now derive w.h.p. windows for $g_x$ and $h_x$ as follows:
\begin{align*}
	g_x &\in [g^-,g^+], \quad g^- \coloneqq \eps l^- - \nu_1 \quad \text{and} \quad g^+ \coloneqq \eps l^+ + \nu_1 \\
	h_x &\in [h^-,h^+], \quad h^- \coloneqq (1-\eps) l^- - \nu_1 \quad \text{and} \quad h^+ \coloneqq (1-\eps) l^+ + \nu_1~.
\end{align*}

Observe that these windows hold for any node in the graph, including nodes that have already been matched and nodes in $R$, even though nodes in $R$ do not participate in this stage. These windows are only used in the analysis and do not need to be known by the nodes. 

We are now ready to prove the first statement that shows, for every node $x \in V$, by how much its live degree drops (in $L$) and how uniformly.

\begin{lemma}[Single oblivious iteration]\label{lem:A-step}
Suppose that $l_x\in[l^-,l^+]$ for every $x\in V$, that $\eps\le1/8$, that $l^+\le\tfrac43l^-$, and that $\eps l^-\ge130\tau$. 
Consider a $\phi$-uniform iteration, where $\phi$ satisfies \eqref{eq:uniform} on $[h^-,h^+]$. Define
\begin{align*}
	X&\coloneqq\phi(h^+)\big(1-\phi(h^+)\big)^{g^--1},\\
	Y&\coloneqq\phi(h^-)\big(1-\phi(h^-)\big)^{g^+-1},\\
	\kappa&\coloneqq\eps(1-\eps)(X+Y), \\
	\psi&\coloneqq l^+\phi(h^-),\\
	\nu_P&\coloneqq 13\sqrt{\eps\psi l^+\tau}+23\tau~.
\end{align*}

Conditioned on the history up to the start of the iteration, with probability at least $1-10ne^{-\tau}$, every node $x\in V$ satisfies
\begin{equation}\label{eq:A-step}
l_x(1-\kappa l^+)-\nu_P
\le l_x'
\le l_x(1-\kappa l^-)+\nu_P.
\end{equation}
\end{lemma}

Before proving the statement, observe what the end goal is. We start with some window $[l^-,l^+]$ for the live degree in $L$, and after some nodes get matched, the window becomes
\[
\big[l^-(1-\kappa l^+)-\nu_P,\;
l^+(1-\kappa l^-)+\nu_P\big].
\]

Both endpoints of the new window are carefully constructed so that the deviation that includes $\kappa$ cancels out so that the new width is
\begin{align*}
	l^+(1-\kappa l^-)+\nu_P - (l^-(1-\kappa l^+)-\nu_P) = (l^+ - l^-) + 2\nu_P~.
\end{align*}

In other words, after one oblivious iteration, the live degree in $L$ goes down (by an amount analyzed later), and the width of the window increases by only $2\nu_P$. This increase needs to be small in order to repeatedly apply \Cref{lem:A-step} until the degrees have dropped sufficiently.

\begin{proof}[Proof of \Cref{lem:A-step}]
	
We condition on the history before this iteration, so the live set $S \subseteq L$ and all numbers $l_x$ are fixed. Let $P\subseteq S$ be the random set of proposers drawn at the beginning of this iteration. The proof proceeds in three steps. In the first part, we prove bounds related to the role assignments to proposer/listener. In the second part, we compute the expected loss of neighbors after fixing the roles. In the third part, we bound this loss with high probability. 
	
\paragraph{Step 1. (Bounds)} Recall that for every $x \in V$, $g_x$ refers to the number of live proposer neighbors of $x$ in $L$ and $h_x$ refers to the number of live listener neighbors of $x$ in $L$. In the calculations preceding the lemma, we showed that w.h.p. 
\begin{equation}\label{eq:roles}
	|g_x-\eps l_x|\le\nu_1,
	\qquad |h_x-(1-\eps)l_x|\le\nu_1
	\quad\text{for every }x\in V~,
\end{equation}
where $\nu_1 = \nu(\eps l^+)$. In particular, $g_x\in[g^-,g^+]$ and $h_x\in[h^-,h^+]$, where 
\[
g^\pm = \eps l^\pm\pm\nu_1,\qquad
h^\pm = (1-\eps)l^\pm\pm\nu_1~.
\]

The assumptions $l^+\le\tfrac43l^-$ and $\eps l^-\ge130\tau$ of the lemma ensure that the deviation $\nu_1$ is small relative to the expected number of proposers:
\begin{align*}
	\nu_1 = \sqrt{3 \eps l^+ \tau} + 3\tau &\le \sqrt{4 \eps l^- \tau} + 3\tau \le \left( \sqrt{4/130} + 3/130 \right) \eps l^-
	< \frac{1}{5} \eps l^- ~.
\end{align*}

Consequently, since $\eps\le1/8$,
\begin{align*}
	g^+ &= \eps l^+ + \nu_1 \le \eps l^+ + \frac15 \eps l^- \leq \frac{6}{5} \eps l^+ \leq \frac{3}{20} l^+, \\
	h^- &= (1-\eps)l^- - \nu_1 \geq (1-6\eps/5)l^- \geq  \frac{51}{80} l^+ \geq \frac{5}{8} l^+~.
\end{align*}

Since $h\phi(h)\le1$ in the range of $h \in [h^-,h^+]$, these inequalities also imply
\begin{equation}\label{eq:zeta}
\psi = l^+ \phi(h^-) \le \frac{l^+}{h^-} \leq \frac85,
\qquad
\zeta\coloneqq g^+\phi(h^-)
\le\frac{g^+}{h^-}\le \frac{24}{100} \le \frac14~.
\end{equation}

The role of $\psi$ will become evident later in Step 3. The quantity $\zeta$ we have defined will play an important role in Step 2. It bounds the expected number of proposals arriving at a listener: $g^+$ is an upper bound on the number of proposer neighbors it can have, and $\phi(h^-)$ is the largest possible proposal probability. Keeping $\zeta$ below $1/2$ is what makes the collision calculations in Step 2 possible.

Fix a proposer set $P$ for which \eqref{eq:roles} holds. From now until the last union bound, the only remaining randomness is in the independent selections made by the proposers.

\paragraph{Step 2. (Listeners) }

Consider a listener $w\in S\setminus P$. It is matched if exactly one of its $g_w$ proposing neighbors selects it. If the individual selection probabilities are $p_1,\ldots,p_g$, this probability is
\[
F(p_1,\dots,p_g) = \sum_{i=1}^g p_i\prod_{j\ne i}(1-p_j)~.
\]

We want to bound $F$ from above using an upper bound for each $p_i$ and bound $F$ from below by using a lower bound for each $p_i$. This is not straightforward because it is not immediately clear how $F$ behaves when increasing or decreasing $p_i$. Recall that since $\phi$ is non-increasing,

\[
\phi(h^+)\le p_i\le\phi(h^-)~.
\]

Let us show that increasing an individual selection probability increases $F$. Fix a proposer $i$, keeping all other selection probabilities unchanged. Let $q_0$ and $q_1$ denote the probabilities that zero or exactly one of the other proposers selects $w$. The expected number of proposals reaching $w$, by Step 1, is at most $\zeta\le1/4$. Hence, the probability that any of them selects $w$ is at most $1/4$, i.e., $q_1\le1/4$ and consequently $q_0\ge3/4$. By independence, the matching probability can be written as
\[
F=p_iq_0+(1-p_i)q_1
=q_1+p_i(q_0-q_1)~.
\]

Crucially, the quantities $q_0$ and $q_1$ do not depend on $p_i$, and
$q_0-q_1>0$. Thus, $F$ increases with $p_i$. This argument is valid as long as the probabilities remain within their bounds. We may therefore decrease every selection probability to $\phi(h^+)$ for a lower bound, or increase every selection probability to $\phi(h^-)$ for an upper bound. Moreover, for a fixed $p \leq \phi(h^-)$, the function $g p (1-p)^{g-1}$ is non-decreasing throughout $[g^-,g^+]$. Thus, replacing $g_w$ by $g^-$ or $g^+$ results in 
\begin{align*}
	g^- \cdot \phi(h^+)(1-\phi(h^+))^{g^- -1} \le\p[w\text{ is matched}\mid P]\le g^+ \cdot \phi(h^-)(1-\phi(h^-))^{g^+ -1}~,
\end{align*}
which by our definitions is equal to
\begin{align} \label{eq:listener-match}
	g^-X\le\p[w\text{ is matched}\mid P]\le g^+Y~.
\end{align}

\paragraph{Step 2. (Proposers) }

Now consider a proposer $u\in P$. If it selects a particular listener $w$, the proposal succeeds exactly when no other proposer adjacent to $w$ selects $w$. Therefore
\[
\p[u\text{ is matched}\mid P]
=\sum_{w\in N_u\cap(S\setminus P)}
\phi(h_u)
\prod_{u'\in N_w\cap P\setminus\{u\}}
\big(1-\phi(h_{u'})\big)~.
\]

Since $\phi(h_u)$ is non-increasing in $h_u$ and $g^+>g^-$, the product in the above expression is between
$(1-\phi(h^-))^{g^+-1}$ and
$(1-\phi(h^+))^{g^--1}$.
Also, since $h_u\phi(h_u)$ is non-decreasing in $h_u$, it is between $h^-\phi(h^-)$ and $h^+\phi(h^+)$. Combining this results in 
\[
h^-\phi(h^-) (1-\phi(h^-))^{g^+-1} \leq \p[u\text{ is matched}\mid P] \leq h^+\phi(h^+) (1-\phi(h^+))^{g^--1}~,
\]
which by our definitions is equal to
\begin{equation}\label{eq:proposer-match}
h^-Y\le\p[u\text{ is matched}\mid P]\le h^+X~.
\end{equation}

Observe that $X$ and $Y$ are positioned on opposite sides of the bounds for the listener and proposer probabilities. A listener uses $X$ in its lower bound, whereas a proposer uses $Y$ in its lower bound. The corresponding upper bounds have the opposite pairing. 

Fix any node $v$, and let $Z_v=l_v-l_v'$ be the number of its live neighbors that become matched. By linearity of expectation, \eqref{eq:listener-match}, and \eqref{eq:proposer-match},
\begin{align*}
\E[Z_v\mid P]
&\ge h_vg^-X+g_vh^-Y \\
&\ge\eps(1-\eps)l_vl^-(X+Y)-\nu_1l^+(X+Y)~,
\end{align*}
where 
\begin{align*}
	h_vg^- \ge ((1-\eps)l_v - \nu_1)(\eps l^- - \nu_1) &= \eps(1-\eps)l_v l^- - ((1-\eps)l_v + \eps l^- )\nu_1 + \nu_1^2 \\
	&\geq \eps(1-\eps)l_v l^- - \nu_1 l^+ \\
	g_v h^- \ge (\eps l_v - \nu_1)((1-\eps)l^- - \nu_1) &= \eps(1-\eps)l_v l^- - (\eps l_v  +(1-\eps)l^-)\nu_1 +\nu_1^2 \\
	&\geq \eps(1-\eps)l_v l^- - \nu_1 l^+~.
\end{align*}

Similarly,
\begin{align*}
\E[Z_v\mid P]
&\le h_vg^+Y+g_vh^+X\\
&\le\eps(1-\eps)l_vl^+(X+Y)
+\nu_1(l^++\nu_1)(X+Y)~,
\end{align*}
where 
\begin{align*}
	h_vg^+ \leq ((1-\eps)l_v + \nu_1) (\eps l^+ + \nu_1) &= \eps(1-\eps)l_v l^+ + ((1-\eps)l_v + \eps l^+ )\nu_1 + \nu_1^2 \\
	&\leq \eps(1-\eps)l_v l^+ + \nu_1 l^+ + \nu_1^2 \\
	g_v h^+ \le (\eps l_v + \nu_1)((1-\eps)l^+ + \nu_1) &= \eps(1-\eps)l_v l^+ + (\eps l_v  +(1-\eps)l^+)\nu_1 +\nu_1^2 \\
	&\leq \eps(1-\eps)l_v l^+ + \nu_1 l^+ + \nu_1^2~.
\end{align*}

The above inequalities follow by simply substituting the role window bounds and observing that $l_v,l^-\leq l^+$. In order to derive a symmetric error bound, we analyze the larger one:
\begin{align*}
	\nu_1(l^++\nu_1)(X+Y) &\leq \nu_1(l^+ + l^+/40)\cdot 2\phi(h^-) \\
	&\leq 41/20 \cdot \nu_1 l^+ \phi(h^-) \\
	&\leq 21/10 \cdot \nu_1 \psi~,
\end{align*}
as $X,Y\le\phi(h^-)$, $\nu_1 < \frac15 \eps l^- \le l^+/40$, and $\psi$ is from our initial definitions. By also recalling the definition of $\kappa$, we have proved
\begin{equation}\label{eq:A-exp}
\kappa l^-l_v-\frac{21}{10}\nu_1\psi
\le\E[Z_v\mid P]
\le\kappa l^+l_v+\frac{21}{10}\nu_1\psi~.
\end{equation}

\paragraph{Step 3. (Concentration)}

The events that different neighbors become matched are dependent, e.g., two proposers may compete for the same listener. Therefore, we will not apply a Chernoff bound directly to the matching indicators. Instead, we express $Z_v$, i.e., the number of neighbors of $v$ that become matched, by counting  monotone events which are negatively associated.

For a proposer $u$ and a live listener $w\in N_u$, let $X_{u,w}$ indicate that $u$ selects $w$. For a fixed $u$, which always proposes to at most one neighbor, these indicators sum to at most one and are hence negatively associated by \Cref{lem:01-na}. The sets of such variables for different proposers are independent, so their union is negatively associated by \Cref{lem:na-union}.

Our goal is to bound the number of neighbors of $v$ that get matched, either as listeners or as proposers. For each listener $w$, define
\[
I_w\coloneqq\sum_{u\in P}X_{u,w},
\qquad
I_w^v\coloneqq\sum_{u\in P\cap N_v}X_{u,w}~.
\]
The sum is over all nodes in $P$ for generality. However, if there is no edge between $u$ and $w$, the corresponding indicator $X_{u,w}$ is automatically zero. The first quantity counts all proposals, from any nodes in $P$, received by $w$. The second counts only proposals from neighbors of $v$. With $[\mathcal E]$ denoting the indicator of event $\mathcal E$, define
\begin{align*}
A_0&\coloneqq\sum_{w\in N_v\cap(S\setminus P)}[I_w\ge1]~,\\
A_1&\coloneqq\sum_{w\in N_v\cap(S\setminus P)}[I_w\ge2]~,\\
A_2&\coloneqq\sum_{w\in S\setminus P}[I_w^v\ge1]~,\\
A_3&\coloneqq\sum_{w\in S\setminus P}
[I_w^v\ge1\text{ and }I_w\ge2]~.
\end{align*}

Intuitively, $A_0$ ($A_1$) counts how many listener neighbors of $v$ get at least one (two) proposal(s) from any node in the graph. Then, $A_2$ counts how many listener nodes in the graph get at least one proposal from a proposer neighbor of $v$. On the other hand, $A_3$ counts how many listener nodes in the graph get (i) at least one proposal from a proposer neighbor of $v$, and (ii) at least two proposals from any node in the graph. Then
\[
Z_v=A_0-A_1+A_2-A_3~.
\]

Indeed, $A_0-A_1$ counts the listeners in $N_v$ that receive exactly one proposal, resulting in a match. The difference $A_2-A_3$ counts the listeners reached by a proposer in $N_v$ whose proposal suffers no collision, which corresponds to the number of matched proposers in $N_v$.

Each summand in each $A_j$ is a non-decreasing function of the indicators associated with one listener. Different listeners use disjoint sets of indicators. Hence, by \Cref{lem:inc-na}, each $A_j$ is a sum of negatively associated indicators. The four sums need not be independent, since we will later apply a union bound. Let us bound the expectation of the counts above. We have
\begin{align*}
	\E[A_0\mid P] &= \sum_{w\in N_v\cap(S\setminus P)}\p[I_w\ge1 \mid P] \\
	&\leq \sum_{w\in N_v\cap(S\setminus P)}g_w\phi(h^-) \leq l^+ g^+ \phi(h^-) 
	\leq l^+ \left(\frac65 \eps l^+\right) \phi(h^-) = \frac65 \eps \psi l^+ \eqcolon \mu_A~,
\end{align*}
since every listener $w$ has $g_w$ proposer neighbors, each of which proposes with probability at most $\phi(h^-)$. For $A_2$, we count listeners reached by proposers in $N_v$. This is at most the number of those proposers that select a live listener, hence 
\begin{align*}
	\E[A_2\mid P] \le\sum_{u\in N_v\cap P}h_u\phi(h_u) \leq g^+ l^+ \phi(h^-) \leq \mu_A~.
\end{align*}

The remaining terms $A_1$ and $A_3$ can be bounded by $A_0$ and $A_2$ respectively, since they are pointwise smaller. Overall, we have 
\begin{align*}
	&\E[A_j\mid P] \le\mu_A,~j\in\{0,1,2,3\}~.
\end{align*}

Applying \Cref{lem:dev} to each $A_j$ and taking a union bound over $v$ gives
\[
|Z_v-\E[Z_v\mid P]|
\le4\nu(\mu_A)
\]
with failure probability $8ne^{-\tau}$. Combining this deviation with the error term of the expectation in \eqref{eq:A-exp}, and using $\psi \leq 8/5$ from Step 1, the total error is at most
\begin{align*}
	\frac{21}{10}\nu_1\psi+4\nu(\mu_A) &\le \frac{21}{10}\nu(\eps l^+)\psi + 4\nu(\frac65 \eps \psi l^+) \\
	&\le \frac{21}{10}(\sqrt{3\eps l^+ \tau} + 3\tau)\psi + 4\left(\sqrt{\tfrac{18}{5} \eps \psi l^+ \tau} + 3\tau\right) \\
	&= \frac{21}{10} \psi \sqrt{3\eps l^+ \tau} + \frac{63}{10} \psi \tau + 4\sqrt{\tfrac{18}{5} \eps \psi l^+ \tau} + 12\tau \\
	&= \left( \frac{21}{10} \sqrt{3\psi} + 4 \sqrt{\frac{18}{5}}\right)\sqrt{\eps \psi l^+ \tau} + \left(\frac{63}{10} \psi + 12\right) \tau \\
	&\le 13 \sqrt{\eps \psi l^+ \tau} + 23\tau = \nu_P~.
\end{align*}

By combining the above with \eqref{eq:A-exp}, we finally prove \eqref{eq:A-step}:
\begin{align*}
	l_v' &= l_v - Z_v \leq l_v - (\kappa l^- l_v - \nu_P) = l_v(1-\kappa l^-) + \nu_P\\
	l_v' &= l_v - Z_v \geq l_v - (\kappa l^+ l_v + \nu_P) = l_v(1-\kappa l^+) - \nu_P
\end{align*}
with failure probability $10ne^{-\tau}$ as desired, since the role assignment fails with probability at most $2ne^{-\tau}$, and the conditional concentration step fails with probability at most $8ne^{-\tau}$.
\end{proof}

\subsection{Whole Stage}

The oblivious stage consists of repeated oblivious iterations, so we want to be able to repeatedly apply \Cref{lem:A-step}. The analysis for a single iteration used a general proposal probability $\phi(h)$, which was necessary because the lemmas will be applied in the analysis of the $k$-machine model algorithm. However, for the purposes of analyzing the whole stage, we will switch to the actual proposal probability $\phi(h)=1/\padL$, since every proposer samples a neighbor in $L$ padded with $\padL$. Substituting this in the definitions of $\psi$ and $\nu_P$ gives
\begin{align*}
\psi&=\frac{l^+}{\padL}~,\\
\nu_P&=13\sqrt{\eps\frac{l^+}{\padL}l^+\tau}+23\tau
=13l^+\sqrt{\frac{\eps\tau}{\padL}}+23\tau~.
\end{align*}

Note that $\psi$ decreases with $l^+$, which we will leverage when adding the errors over all iterations. For many variables in this section we will use a subscript $i$ to denote the iteration number, with $i=0$ denoting the value after the initial split into $L$ and $R$, but before the first oblivious iteration.

We first define the windows intended to contain every node's live degree. After the initial split, these are
\[
l_0^+ = \padL,
\qquad l_0^- = (1-\rho)(d-D)-\nu(\rho d)~,
\]
by \Cref{lem:split}. The initial \emph{width} of the window is
\begin{align}
W_0\coloneqq l_0^+-l_0^- &= \left\lceil(1-\rho)d+\nu(\rho d)\right\rceil - (1-\rho)(d-D)+\nu(\rho d) \nonumber\\
&\le(1-\rho)D+2\nu(\rho d)+1~. \label{eq:W0}
\end{align}

Before diving into the analysis, let us define and index the variables we will manipulate. The goal is to perform oblivious iterations until the upper bound on the live degrees is below a certain target value $\lambda$.
	
\begin{definition}[Windows and width for the oblivious stage]\label{def:A-env}
Assume $l_0^-\le l_0^+$ and a target $0<\lambda<l_0^+$. Until the upper bound reaches $\lambda$, let
\begin{align*}
l_{i+1}^+&= l_i^+(1-\kappa_i l_i^-)+\nu_{P,i}~,\\
l_{i+1}^-&= l_i^-(1-\kappa_i l_i^+)-\nu_{P,i}~,\\
\nu_{P,i}&= 13l_i^+\sqrt{\frac{\eps\tau}{\padL}}+23\tau~,
\end{align*}
where $\kappa_i$ is the quantity from \Cref{lem:A-step} with $l^-=l_i^-$, $l^+=l_i^+$, and $\phi=1/\padL$. Let $W_i\coloneqq l_i^+-l_i^-$ and let $K$ be the first index for which $l_K^+\le\lambda$.
\end{definition}

The index $i$ counts completed iterations, so $i=0$ refers to the start of the stage, after the initial split. The sequence of windows in \Cref{def:A-env} can be computed by all nodes using public parameters, so every node can compute $K$ and knows when to terminate the oblivious stage. Rewriting the width of window $i+1$ gives
\begin{align}
W_{i+1}=  l_{i+1}^+-l_{i+1}^- &= l_i^+(1-\kappa_i l_i^-)+\nu_{P,i} - l_i^-(1-\kappa_i l_i^+)+\nu_{P,i} \nonumber \\
&= (l_i^+ - l_i^-) + 2 \nu_{P,i} \nonumber \\
&= W_i+2 \nu_{P,i} \label{eq:A-width}~,
\end{align}
so subtracting any two consecutive widths gives $2 \nu_{P,i}$.

The difficulty in applying the single-iteration \Cref{lem:A-step} repeatedly is that the degrees decrease while the window width increases. Eventually, the width could become large compared with the degrees, preventing us from applying the single-iteration lemma. The following whole-stage lemma ensures that the upper bound on the live degrees reaches the target $\lambda$ before that happens.

\begin{lemma}[Whole oblivious stage]\label{lem:A-env}
Suppose that $\eps\le1/8$, $\padL\ge\tau/\eps$, and $0<\lambda<l_0^+\le\padL$. Define
\[
N_A\coloneqq26\sqrt{\frac{\padL\tau}{\eps}}
\left(2+\ln\frac{l_0^+}{\lambda}\right)~.
\]
If
\begin{equation}\label{eq:A-budget}
W_0+N_A\le\lambda/4~,
\end{equation}
then the following hold:
\begin{enumerate}[label=(\alph*)]
	\item\label{lem:A-env:a} $K\le\padL/(\eps\lambda)+1$~.
	\item\label{lem:A-env:b} $W_i\le W_0+N_A$, and $0<l_i^+\le l_0^+\le\padL$ for every $i\le K$~.
	\item\label{lem:A-env:c} $3\lambda/4\le l_K^+\le\lambda$~.
\end{enumerate}
\end{lemma}

Since $W_0$ is the initial width of the live degree window, the interpretation of \eqref{eq:A-budget} is that $N_A$ is the upper bound on the total increase in width over the whole stage. In other words, both the initial width and all later increases must collectively be below $\lambda/4$. 

\begin{proof}[Proof of \Cref{lem:A-env}]
First, since $W_0\ge0$, and $\padL\ge\tau/\eps$, and $\lambda<l_0^+$ by assumption, \eqref{eq:A-budget} implies
\begin{equation}\label{eq:A-large-target}
\lambda\ge 4N_A = 104 \sqrt{\frac{\padL\tau}{\eps}}
\left(2+\ln\frac{l_0^+}{\lambda}\right) \ge208\sqrt{\frac{\padL\tau}{\eps}}
\ge208\frac{\tau}{\eps}~.
\end{equation}
We prove that $W_i\le W_0+N_A$ and $0<l_i^+\le l_0^+\le\padL$ for every $i\le K$ by induction. Both statements clearly hold for $i=0$. Suppose they hold through index $i<K$. We will prove them for index $i+1$. First, we verify the assumptions of the single-iteration \Cref{lem:A-step} at each index $j\le i$. First, observe that
\[
l_j^-=l_j^+-W_j\ge l_j^+-(W_0 + N_A) \geq l_j^+- \lambda/4 \geq l_j^+- l_j^+/4 = 3l_j^+/4 > 3\lambda/4 \ge156\frac{\tau}{\eps}
\ge130\frac{\tau}{\eps}~.
\]

From the above we can extract $l_j^- \geq 3l_j^+/4$ and $\eps l_j^- \geq 130\tau$, which are some of the assumptions of \Cref{lem:A-step}. The last assumption we need to fulfill is that $\phi=1/\padL$ satisfies \eqref{eq:uniform}. To that end, observe that the role-bound calculation in Step~1 of the proof of \Cref{lem:A-step} gives $\nu_{1,j}<\eps l_j^-/5$. Hence
\[
h_j^+=(1-\eps)l_j^++\nu_{1,j}
\le(1-4\eps/5)l_j^+\le l_j^+\le\padL~,
\]
so $\phi=1/\padL$ satisfies \eqref{eq:uniform} on the required range. Thus the live window of index $j$ satisfies all the assumptions of \Cref{lem:A-step}. Next, we will show that the upper endpoints of the windows decrease, so $0<l_j^+\le l_0^+\le\padL$ throughout the induction.

\paragraph{Step 1. (Upper bound decrease)} From Step 1 of the proof of \Cref{lem:A-step},
\[
g_j^+\le\frac65\eps l_j^+\le\frac65\eps\padL~.
\]
For $\phi=1/\padL$, it holds that $X_j \geq Y_j$ and
\begin{align*}
	X_j,Y_j \geq \frac1{\padL}
	\left(1-\frac{1}{\padL}\right)^{g_j^+} \geq  \frac1{\padL}
	\left(1-\frac{g_j^+}{\padL}\right) \ge\frac{1-6\eps/5}{\padL}~.
\end{align*}

Recall that by \Cref{def:A-env}, the upper endpoint $l_j^+$ of the window decreases by $l_j^+ \kappa_j l_j^- - \nu_{P,j}$. Hence, we aim to bound both terms. Recall that $\kappa_j=\eps(1-\eps)(X_j+Y_j)$. Using $l_j^-\ge3l_j^+/4$ and $\eps\le1/8$, we obtain
\begin{equation*}
\kappa_j l_j^-
\ge2\eps(1-\eps)(1-6\eps/5)\frac{3l_j^+}{4\padL} \ge1.1\eps\frac{l_j^+}{\padL}~.
\end{equation*}

Next we bound the error term $\nu_{P,j}$. We do this by comparing it to the term $\eps(l_j^+)^2/\padL$. By \eqref{eq:A-large-target} it holds that $l_j^+ \geq 208 \sqrt{\padL \tau /\eps}$, and hence
\begin{align*}
\frac{\nu_{P,j}}{\eps(l_j^+)^2/\padL}
&=\frac{13\sqrt{\padL\tau/\eps}}{l_j^+}
+\frac{23\padL\tau}{\eps(l_j^+)^2}\\
&\le\frac{13}{208}+\frac{23}{208^2}<0.1~.
\end{align*}

The endpoint decreases by $l_j^+\kappa_jl_j^- - \nu_{P,j}$, so combining the two previous bounds yields
\begin{align*}
	l_{j+1}^+ &\le l_j^+ - l_j^+ \kappa_j l_j^- + \nu_{P,j} \\
	& \le l_j^+ - 1.1\frac{\eps(l_j^+)^2}{\padL} + 0.1\frac{\eps(l_j^+)^2}{\padL} \\
	&\le l_j^+ - \frac{\eps}{\padL}(l_j^+)^2~.
\end{align*}

Set $a\coloneqq\eps/\padL$. The decrease established above says
\[
l_j^+-l_{j+1}^+\ge a(l_j^+)^2.
\]

In particular, $l^+_{j+1} \leq l^+_{j}$, implying $l^+_{j+1} \leq l^+_{j}\leq l^+_0 \leq \padL$, where the last inequality is due to the assumption of our lemma. To show that $l^+_{j+1} > 0$, notice that the role-bound calculation in Step~1 of the proof of \Cref{lem:A-step} gives $g_j^-\ge4\eps l_j^-/5\ge104\tau>1$, implying that $X_j,Y_j\le1/\padL$. We can plug these in the recurrence of \Cref{def:A-env} to get 
\begin{align*}
	l^+_{j+1} &= l^+_j(1-\kappa_j l_j^-)+\nu_{P,j} \\
	&\geq l^+_j(1-\kappa_j l_j^+) \\
	&\geq l^+_j \left(1-\eps(1-\eps) \frac{2l_j^+}{\padL}\right) \\
	&\geq l^+_j (1-2\eps) > 0~.
\end{align*}

Thus, $0<l_{j+1}^+\le l_j^+\le l_0^+\le\padL$, so we can write the following difference of reciprocals:
\[
\frac1{l_{j+1}^+}-\frac1{l_j^+}
=\frac{l_j^+-l_{j+1}^+}{l_j^+l_{j+1}^+} \geq \frac{a(l_j^+)^2}{(l_j^+)^2}
\ge a~.
\]

Each iteration therefore increases the reciprocal $1/l_j^+$ by at least $a$. Summing over the first $j$ iterations gives
\[
\frac1{l_j^+}\ge\frac1{l_0^+}+ja~.
\]

Rearranging, we obtain
\begin{equation}\label{eq:A-decay}
	l_j^+\le\frac1{1/l_0^++ja}~.
\end{equation}

For the current index $i<K$, we still have $l_i^+>\lambda$. Consequently,
\[
ia\le\frac1{l_i^+}-\frac1{l_0^+}< \frac1{l_i^+} < \frac1\lambda~,
\]
so $i<\padL/(\eps\lambda)$.

\paragraph{Step 2. (Width increase)} We need to prove $W_{i+1}\le W_0+N_A$, which we do by analyzing
\begin{align*}
	W_{i+1}-W_0
	=2\sum_{j=0}^i\nu_{P,j} &= 26\sqrt{\frac{\eps\tau}{\padL}}
	\sum_{j=0}^i l_j^+
	+46\tau (i+1) \\
	&< 26\sqrt{\frac{\eps\tau}{\padL}}
	\sum_{j=0}^{\padL/(\eps\lambda)} l_j^+
	+46\tau \left(\frac{\padL}{\eps\lambda}+1\right)~,
\end{align*}
where $i$ is upper bounded by $\padL/(\eps\lambda)$. It remains to bound the sum. Using \eqref{eq:A-decay} we can bound
\begin{align}
\sum_{j=0}^{\padL/(\eps\lambda)} l_j^+
&\le l_0^++\int_0^{\padL/(\eps\lambda)}\frac{dt}{1/l_0^++ta}\notag\\
&=l_0^++\frac1a\ln\left(1+\frac{\padL}{\eps\lambda}a l_0^+\right)
\le l_0^++\frac1a\ln\left(1+\frac{l_0^+}{\lambda}\right)~.\label{eq:A-sums}
\end{align}

Hence, 
\begin{align*}
W_{i+1}-W_0
&\le26\sqrt{\frac{\eps\tau}{\padL}}
\left(l_0^++\frac{\padL}{\eps}\ln\left(1+\frac{l_0^+}{\lambda}\right)\right)
+46\tau\left(\frac{\padL}{\eps\lambda}+1\right)~.
\end{align*}

To compare this with $N_A$, we divide by $\sqrt{\padL\tau/\eps}$ and arrive at
\begin{align*}
	\frac{W_{i+1}-W_0}{\sqrt{\padL\tau/\eps}}
	&\le26 \cdot \frac{\eps}{\padL}
	\left(l_0^++\frac{\padL}{\eps}\ln\left(1+\frac{l_0^+}{\lambda}\right)\right)
	+\frac{46\tau}{\sqrt{\padL\tau/\eps}}\left(\frac{\padL}{\eps\lambda}+1\right)~.
\end{align*}

Let us analyze the terms separately. The first one is bounded by
\begin{align*}
	&26 \left( \frac{\eps l_0^+}{\padL}  + \ln\left(1+\frac{l_0^+}{\lambda}\right) \right) \le26\left(\eps+\ln2+\ln\frac{l_0^+}{\lambda}\right)~,
\end{align*}
where we use $l_0^+\le\padL$ and $\ln(1+l_0^+/\lambda)\le\ln2+\ln(l_0^+/\lambda)$ since $l_0^+/\lambda>1$. 
The second one is bounded by
\begin{align*}
	46 \left( \frac{\tau \padL}{\eps \lambda {\sqrt{\padL\tau/\eps}}} +  \frac{\tau}{{\sqrt{\padL\tau/\eps}}} \right) \leq 46 \left(\frac{1}{208} + \eps\right)
\end{align*}
where we use that the target bound $\lambda \ge208\sqrt{\padL\tau/\eps}$ holds by \eqref{eq:A-large-target}, and $\tau\le\eps\sqrt{\padL\tau/\eps}$ since $\tau \leq \padL \eps$ by the lemma assumption. Combining the two terms gives
\begin{align*}
	\frac{W_{i+1}-W_0}{\sqrt{\padL\tau/\eps}} &\leq 26\left(\eps+\ln2+\ln\frac{l_0^+}{\lambda}\right) + 46 \left(\frac{1}{208} + \eps\right) \\
	&\le26\left(2+\ln\frac{l_0^+}{\lambda}\right)~.
\end{align*}

Thus $W_{i+1}-W_0\le N_A$, which completes the joint induction (part~(b) of the claim). Taking $i=K-1$ in the iteration bound at the end of Step 1 proves part~(a). For part~(c), the last iteration starts with $l_{K-1}^+>\lambda$ by definition. Hence,
\begin{align*}
	l_K^+&\ge l_{K-1}^+(1-\kappa_{K-1}l_{K-1}^-) + \nu_{P,K-1} \\
	&\ge l_{K-1}^+(1-\kappa_{K-1}l_{K-1}^-) \\
	&\ge (1-2\eps)\lambda \\
	&\ge3\lambda/4~,
\end{align*}
since 
\begin{align*}
	\kappa_{K-1}l_{K-1}^- &\leq \eps(1-\eps)(X_{K-1}+Y_{K-1}) l_{K-1}^- \\
	&\leq 2\eps(1-\eps) l_{K-1}^+/\padL \\
	&\leq 2\eps~,
\end{align*}
where $X_{K-1},Y_{K-1} \leq 1/\padL$ and $l_{K-1}^+/\padL \leq 1$. The upper bound of $l_K^+\le\lambda$ follows from the definition of $K$.
\end{proof}

We can finally relate these windows to the actual live degrees and give a concise statement.

\begin{theorem}[The oblivious stage]\label{thm:A}
Suppose that the assumptions of \Cref{lem:A-env} hold and that $l_x\in[l_0^-,l_0^+]$ for every node $x \in V$ at the start of the stage. With probability at least $1-10nKe^{-\tau}$, after $K$ oblivious iterations,
\[
l_x\in[l_K^-,l_K^+]\quad\text{for every }x\in V,
\qquad l_K^+\le\lambda,
\qquad l_K^+-l_K^-\le W_0+N_A~.
\]
\end{theorem}

\begin{proof}
	By \Cref{lem:A-env}, we can apply \Cref{lem:A-step} repeatedly, accumulating a failure probability of at most $10ne^{-\tau}$ per application. Since the initial window holds by assumption, a union bound
	over the $K$ possible failures gives total failure
	probability at most $10nKe^{-\tau}$. The final endpoint and
	width bounds follow from \Cref{lem:A-env}.
\end{proof}

\section{The Mop-up Stage}\label{sec:mopup}

After the oblivious stage, every node has at most $\lambda$ live neighbors in $L$ by \Cref{thm:A}, while all nodes in $R$ are still live. We set $\lambda=\epsb\padR$, so that at the start of the mop-up stage, every node has considerably more live neighbors in $R$ than in $L$. The aim of the mop-up stage is to match the remaining live nodes in $L$ to nodes in $R$. In every iteration, live nodes in $L$ propose and live nodes in $R$ listen. Thus, unlike the previous stage, the roles do not need to be sampled.

Let $S\subseteq L$ and $Q\subseteq R$ be the live nodes at the start of an iteration. For every node $x\in V$, define
\[
l_x\coloneqq|N_x\cap S|,
\qquad b_x\coloneqq|N_x\cap Q|~,
\]
and let $l_x'$ and $b_x'$ be the same quantities at the end of that iteration. Here $b_x$ counts the available neighbors in the reservoir $R$. We always have $b_x\le\padR$ conditioned on the initial split by \Cref{lem:split}. For this stage, we only need an upper bound $l^+$ on the number of competitors and a lower bound $b^-$ on the number of available listeners. For our convenience, set $\gamma\coloneqq1-1/\padR$, which simply represents the probability that a proposer does not sample a certain node in $R$.

\subsection{Single Iteration}

\begin{lemma}[Single mop-up iteration]\label{lem:B-step}
Suppose that $\padR>1$, $0\le l^+\le\padR$, and $b^-\ge0$ satisfy $l_x\le l^+$ and $b_x\ge b^-$ for every node $x\in V$. Define
\[
\sigma\coloneqq\frac{b^-}{\padR}\gamma^{l^+},
\qquad \nu_B\coloneqq2\nu(l^+)~.
\]

Conditioned on the history before the iteration, with probability at least $1-8ne^{-\tau}$, every node satisfies
\begin{equation}\label{eq:B-step}
l_x'\le l_x(1-\sigma)+\nu_B,
\qquad
b_x'\ge b_x\left(1-\frac{l^+}{\padR}\right)-\nu_B~.
\end{equation}
\end{lemma}

The quantity $\sigma$ is a lower bound on the probability that a live node of $L$ becomes matched. The factor $b^-/\padR$ accounts for finding a live listener, and $\gamma^{l^+}$ accounts for avoiding a collision with other proposers there.

\begin{proof}
Condition on the history, so $S \subseteq L$, $Q \subseteq R$, and the live degrees are fixed.

\paragraph{Step 1. (Expected changes)}
Consider a listener $w\in Q$. Each of its $l_w$ live neighbors in $L$ samples it independently with probability $1/\padR$ and the proposal is successful if there are no collisions, which happens with probability $\gamma^{l_w-1}$. Hence, node $w$ becomes matched with probability
\[
\p[w\text{ is matched}]
=\sum_{u \in N_w \cap S} \frac{1}{\padR} \gamma^{l_w-1} = \frac{l_w}{\padR}\gamma^{l_w-1}
\le\frac{l^+}{\padR}~.
\]

Next, consider a proposer $u\in S$. It becomes matched to a live listener $w\in N_u\cap Q$ if it samples $w$ and none of the other $l_w-1$ proposers samples $w$. Since $u$ can sample only one node, we can add these probabilities over its live listener neighbors:
\begin{align*}
\p[u\text{ is matched}]
&=\sum_{w\in N_u\cap Q}\frac1{\padR}\gamma^{l_w-1} \ge\frac{b_u}{\padR}\gamma^{l^+}
\ge\frac{b^-}{\padR}\gamma^{l^+}=\sigma~.
\end{align*}

By linearity of expectation, for every node $v$,
\[
\E[l_v-l_v']\ge\sigma l_v,
\qquad
\E[b_v-b_v']\le\frac{l^+}{\padR}b_v~.
\]

\paragraph{Step 2. (Concentration)}
As in Step 3 of the proof of \Cref{lem:A-step}, let $X_{u,w}$ indicate that proposer $u\in S$ samples $w\in R$, with $X_{u,w}=0$ if $u$ and $w$ are not neighbors. For each fixed $u$, these indicators sum to at most one. Different proposers sample independently. Hence all the indicators together are negatively associated by \Cref{lem:01-na,lem:na-union}.

Define
\[
I_w\coloneqq\sum_{u\in S}X_{u,w},
\qquad I_w^v\coloneqq\sum_{u\in S\cap N_v}X_{u,w}~.
\]

These count all proposals to $w$, and proposals to $w$ from neighbors of $v$, respectively. The two losses can be written as
\begin{align*}
b_v-b_v'
&=\sum_{w\in N_v\cap Q}[I_w\ge1]
-\sum_{w\in N_v\cap Q}[I_w\ge2]~,\\
l_v-l_v'
&=\sum_{w\in Q}[I_w^v\ge1]
-\sum_{w\in Q}[I_w^v\ge1\text{ and }I_w\ge2]~.
\end{align*}

The first difference counts the listener neighbors of $v$ receiving exactly one proposal. The second counts listeners reached without a collision by a proposer neighbor of $v$, and hence counts the matched proposers in $N_v$.

Each summand is a non-decreasing function of the indicators for one listener. Distinct listeners use disjoint sets of indicators, so each sum consists of negatively associated variables by \Cref{lem:inc-na}. We want to show that each of the four sums has expectation at most $l^+$. We derive
\begin{align*}
	\E \left[ \sum_{w\in N_v\cap Q}[I_w\ge1] \right] \leq \sum_{w\in N_v\cap Q} \E[I_w]  \leq \sum_{w\in N_v\cap Q} \frac{l_w}{\padR} \leq \frac{b_v l^+}{\padR}\le l^+~,
\end{align*}

since the initial split guarantees $b_v\leq \padR$. The expectation of the following sum is trivially bounded by the first sum, since every node receiving at least two proposals also receives at least one proposal. Next, 
\begin{align*}
		\E \left[ \sum_{w\in Q}[I_w^v\ge1] \right] \leq \sum_{w\in Q} \E[I_w^v] \leq l_v \leq l^+~,
\end{align*}
since the number of live listeners reached by the proposer neighbors of $v$ is at most the number of proposer neighbors of $v$, since each proposer only proposes to at most one neighbor. Similarly to the previous case, the expectation of the following sum is trivially bounded by the first one, since it only adds restrictions to the number of nodes counted.

Applying \Cref{lem:dev} to all four sums and taking a union bound over $v$ gives failure probability at most $8ne^{-\tau}$. Each difference of two sums deviates from its expectation by at most $2\nu(l^+)$. Combining this with Step 1 gives
\begin{align*}
	l_x-l'_x \geq \sigma l_x - 2\nu(l^+) \quad&\iff\quad l'_x \leq l_x(1-\sigma) + \nu_B \\
	b_x-b_x' \leq \frac{l^+}{\padR} b_x + 2\nu(l^+) \quad&\iff\quad b'_x \geq b_x(1-\frac{l^+}{\padR}) - \nu_B~,
\end{align*}
proving the claim.
\end{proof}

\subsection{Whole Stage}

After the oblivious stage, there are fewer live nodes in $L$ than in $R$. After each mop-up iteration, many nodes in $L$ match to nodes in $R$. Eventually, there will be very few live nodes in $L$ and to ensure a good matching probability, we need to make sure that enough live nodes remain in $R$. The goal of this stage is to match every remaining live node in $L$, so that all remaining live nodes in the graph are in $R$. As before, we first define bounds that all nodes can compute locally, so that they know when to terminate the stage, and then show that the actual live degrees satisfy them with high probability.

\begin{definition}[Bounds for the mop-up stage]\label{def:B-env}
Starting from $l_0^+\ge0$ and $b_0^-\ge0$, define
\begin{align*}
l_{j+1}^+&= l_j^+(1-\sigma_j)+\nu_{B,j},\\
b_{j+1}^-&= b_j^-\left(1-\frac{l_j^+}{\padR}\right)-\nu_{B,j},\\
\sigma_j&= \frac{b_j^-}{\padR}\gamma^{l_j^+},
\qquad \nu_{B,j}= 2\nu(l_j^+)~.
\end{align*}
Let $l^*\coloneqq256\tau$ and let $J^*$ be the first index with $l_{J^*}^+\le l^*$.
\end{definition}

As before, a subscript $j$ denotes the value at the beginning of iteration $j$. The indexing starts at zero for this stage. When plugging in the actual values, we will set $l_0^+=\lambda$ and $b_0^-=\rho(d-D)-\nu(\rho d)$, the lower bound from the initial split. The index $J^*$ only divides the analysis into two parts, depending on the number of live neighbors in $L$. The algorithm itself performs the same mop-up iteration throughout all $J$ iterations.

\begin{lemma}[Whole mop-up stage, first part]\label{lem:B-env}
Suppose that $0<\epsb\le1/16$, $0\le l_0^+\le\min\{\epsb\padR,n\}$, and $3\padR/4\le b_0^-\le\padR$. Define
\[
N_B\coloneqq76\sqrt{l_0^+\tau}+28\tau\lceil\log_{3/2}n\rceil~.
\]
If $N_B\le\padR/10$, then
\begin{enumerate}[label=(\alph*)]
\item\label{lem:B-env:a} $l_j^+\le(2/3)^j l_0^+$ for all $j\le J^*$, and $J^*\le\lceil\log_{3/2}n\rceil$,
\item\label{lem:B-env:b} for all $j\le J^*$,
\[
b_j^-\ge b_0^--(1+2\epsb)l_0^+-N_B/2\ge5\padR/8~.
\]
\end{enumerate}
\end{lemma}

The first statement gives a constant-factor decrease in the number of live neighbors in $L$ in every iteration up to $J^*$. The second says that every node keeps at least a constant fraction of its reservoir neighbors. We prove them together because each is needed to establish the other.

\begin{proof}
Both statements hold trivially at index zero. If $J^*=0$, there is nothing left to prove. Otherwise, suppose the statements hold through some $j<J^*$.

\paragraph{Step 1. (Decrease in $L$)}
Since $j<J^*$, we have $l_j^+>256\tau>1$. Since $b_j^-\ge5\padR/8$ and $l_j^+\le\epsb\padR$, Bernoulli's inequality gives
\begin{align*}
	\gamma^{l_j^+} &= (1-1/\padR)^{l_j^+} \ge1-\frac{l_j^+}{\padR}\ge\frac{15}{16} \\
	\sigma_j&=\frac{b_j^-}{\padR}\gamma^{l_j^+} \ge\frac58\cdot\frac{15}{16}=\frac{75}{128}~.
\end{align*}

Also,
\[
\frac{\nu_{B,j}}{l_j^+} = \frac{2}{l_j^+} \left( \sqrt{3l_j^+ \tau} + 3\tau \right)
=2\sqrt{\frac{3\tau}{l_j^+}}+\frac{6\tau}{l_j^+}
\le2\sqrt{\frac3{256}}+\frac6{256}<0.24~.
\]

Substituting in the recurrence \Cref{def:B-env},
\[
l_{j+1}^+\leq  l_j^+(1-\sigma_j)+\nu_{B,j} \le\left(1-\frac{75}{128}+0.24\right)l_j^+
\le\frac23l_j^+~,
\]
proving part~(a) of the induction. Starting from $l_0^+\le n$, this decrease reaches $l^*>1$ after at most $\lceil\log_{3/2}n\rceil$ iterations if the induction continues.

\paragraph{Step 2. (Loss from $R$)} In order to bound the loss from the reservoir $R$, we subtract the two recurrences in \Cref{def:B-env}:
\begin{align*}
b_{i+1}^--l_{i+1}^+
&=b_i^--l_i^+-\frac{b_i^-l_i^+}{\padR}
+l_i^+\sigma_i-2\nu_{B,i}\\
&=b_i^--l_i^+-\frac{b_i^-l_i^+}{\padR}
\big(1-\gamma^{l_i^+}\big)-2\nu_{B,i}~.
\end{align*}

In addition to the main term $b_i^--l^+_i$, there is the term involving collisions and the concentration error. Because $0\le b_i^-\le\padR$ and $1-\gamma^{l_i^+}\le l_i^+/\padR$ by Bernoulli's inequality, the collision term is at most $(l_i^+)^2/\padR$.

The geometric decrease from Step 1 gives
\[
\sum_{i=0}^j(l_i^+)^2
\le(l_0^+)^2\sum_{i\ge0}(4/9)^i
= \frac{1}{1-4/9} (l_0^+)^2
=\frac95(l_0^+)^2~.
\]

It also gives the following bound on the errors, using $j+1\le\lceil\log_{3/2}n\rceil$:
\begin{align}
\sum_{i=0}^j\nu_{B,i}
&\le2\sqrt{3l_0^+\tau}\sum_{i\ge0}(2/3)^{i/2}
+6\tau\lceil\log_{3/2}n\rceil\notag\\
&\le 19 \sqrt{l_0^+\tau}
+7\tau\lceil\log_{3/2}n\rceil=N_B/4~.\label{eq:B-noise}
\end{align}

Adding the difference recurrence from $i=0$ to $j$ and using $l_{j+1}^+\ge0$, we obtain
\begin{align*}
b_{j+1}^-
&\ge b_0^--l_0^+-\frac{9(l_0^+)^2}{5\padR}
-2\sum_{i=0}^j\nu_{B,i}\\
&\ge b_0^--(1+2\epsb)l_0^+-N_B/2~,
\end{align*}
since we have assumed that $l_0^+\le\epsb\padR$. Finally,
\[
b_0^--(1+2\epsb)l_0^+-N_B/2
\ge\left(\frac34-\frac9{128}-\frac1{20}\right)\padR
\ge\frac58\padR~.
\]

This proves the reservoir bound at index $j+1$ and completes the induction. The decrease from Step 1 now also proves the bound $J^* \leq \lceil\log_{3/2}n\rceil$.
\end{proof}

Once the upper bound $l_j^+$ reaches $l^*=256\tau$, the additive error in \Cref{lem:B-step} is too large to prove the same constant-factor decrease. We therefore analyze the remaining iterations differently. First, we bound how many reservoir neighbors can be lost. Then, for each live node of $L$, we bound the probability that it remains unmatched for the remainder of the iterations.

\begin{theorem}[The mop-up stage]\label{thm:B}
Suppose that the assumptions of \Cref{lem:B-env} hold and that initially $l_x\le l_0^+$ and $b_x\ge b_0^-$ for every node. If
\[
N_C\coloneqq318\tau J\le\padR/16~,
\]
then, with probability at least $1-9nJe^{-\tau}$, all nodes of $L$ are matched after $J$ mop-up iterations.
\end{theorem}

\begin{proof}
We divide the $J$ iterations into the first $J^*$ iterations and the remaining ones.

\paragraph{Step 1. (The first $J^*$ iterations)}\label{stage:1}
Apply \Cref{lem:B-step} repeatedly with the bounds from \Cref{def:B-env}. At each iteration we condition on all earlier bounds holding. By \Cref{lem:B-env} and a union bound, with failure probability at most $8nJ^*e^{-\tau}$, every node $x \in V$ satisfies
\[
l_x\le l^*,\qquad b_x\ge5\padR/8
\]
at the end of these iterations.

\paragraph{Step 2. (The remaining iterations)}\label{stage:2}

Fix any history of the first $J^*$ iterations for which the bounds from Step~1 hold. All probabilities below are conditional on this history. We will add the failure probability of Step~1 at the end. 

Live degrees never increase, so $l_x\le l^*$ throughout the remaining iterations. Let us bound how many reservoir neighbors a node loses in any one iteration. By applying \Cref{lem:B-step} with $l^+=l^*$ and $b^-=0$, we see that
\begin{align*}
	b_x-b_x' &\leq \frac{b_xl^*}{\padR} + 2\nu(l^*) \\
	&\leq l^* + 2\sqrt{3l^* \tau} + 6\tau \\
	&\leq 256\tau + 32 \sqrt{3}\tau + 6\tau \\
	&\leq 318 \tau~,
\end{align*}
since $l^+ \leq l^*$ and $b_x\leq \padR$, with failure probability at most $8ne^{-\tau}$. The total loss over the remaining iterations is therefore at most $318 \tau J = N_C$, since $J-J^*\leq J$, if the degree bounds hold.

Recall that after $J^*$ iterations, it holds that $b_x\geq 5\padR/8$ by \Cref{lem:B-env}. Hence, for this part of the stage,
\[
b_x\ge\frac58\padR-N_C \ge\frac9{16}\padR~.
\]

Fix a node $u\in L$ that is still live at the beginning of an iteration. For any fixed preceding history in which the loss bounds above have held, the calculation in \Cref{lem:B-step} (Step 1) gives
\begin{align*}
\p[u\text{ is matched} \mid \text{history}] \geq \frac{b_u}{\padR} \gamma^{l^*-1}
\ge\frac9{16}\gamma^{l^*}
\ge\frac9{16}\left(1-\frac{l^*}{\padR}\right)
\ge\frac12~,
\end{align*}
where we use the lemma assumption and $J\geq 1$ to get
\begin{align*}
	318\tau J \leq \padR/16 \quad\iff\quad 5088 \tau J &\leq \padR \\
	9l^* &\leq \padR \\
	l^* / \padR &\leq 1/9~.
\end{align*}

Write $T=J-J^*$ and fix a node $u\in L$. For $t\in\{0,\ldots,T\}$, let $E_t(u)$ be the event that $u$ is still unmatched after the first $t$ remaining iterations and every node loses at most $318\tau$ live reservoir neighbors in each of these iterations.

Fix $t<T$. The event $E_t(u)$ is determined by the history through
iteration $t$. For every such history in which $E_t(u)$ holds, the
reservoir lower bound implies that $u$ survives iteration $t+1$ with
probability at most $1/2$. Since $E_{t+1}(u)$ requires both $E_t(u)$
and survival in iteration $t+1$, we obtain
\[
\p[E_{t+1}(u)]
\leq \p[E_t(u) \cap \{u \text{ survives iteration } t+1\}]
\leq \frac12 \p[E_t(u)]~.
\]

Since $\p[E_0(u)]\le1$, iterating this inequality yields $\p[E_T(u)]\le2^{-T}$. By the definition of $J$ in \Cref{alg:main} and the bound $J^*\le\lceil\log_{3/2}n\rceil$, we have $T\ge\lceil3\tau/2\rceil$. Hence
\[
\p[E_T(u)]\le2^{-T}\le2^{-\lceil3\tau/2\rceil}\le e^{-\tau}~.
\]

A union bound over $u\in L$ gives probability at most $ne^{-\tau}$ that some node remains unmatched while all the loss bounds hold. The probability that any loss bound fails is at most $8nTe^{-\tau}$, by a union bound over the remaining iterations. These estimates hold conditional on every successful Step~1 history.
Adding the probability that Step~1 fails, we conclude that the overall
failure probability is at most
\[
8nJ^*e^{-\tau} + 8nTe^{-\tau} + ne^{-\tau}
\leq 9nJe^{-\tau}~,
\]
as claimed.
\end{proof}

The bound $N_C$ allows a loss of $318\tau$ in every remaining iteration. This is a crude bound, but it is sufficient here. Since $J=O(\tau)$, it holds that $N_C=O(\tau^2)$, which bounds the loss of live neighbors in $R$ for each node, which  we will later need to account for in the main theorem.

\section{Degree Reduction and the Main Result}\label{sec:main}

In this section, we go through and choose all the parameters needed so that the oblivious and mop-up analyses both apply. The main goal is to show that after these two stages every node of $L$ is matched. Afterwards, we analyze the finishing stage on $R$ and choose the sampling probability $\rho$. Recall that during the initial split, every node joins $R$ with probability $\rho$. 

\subsection{Degree Reduction}

\begin{theorem}[Degree reduction]\label{thm:reduction}
Let $\eps=1/8$ and $\epsb=1/16$. Suppose that $\rho\in[1/n,1/2]$ satisfies
\begin{equation}\label{eq:star}
\rho d\ge64D+4800\sqrt{d\tau}\,\Lambda+10^4\tau^2~,
\end{equation}
and define
$$
\Lambda\coloneqq2+\ln\frac{32}{\rho} > 6~.
$$

Let $K$ be defined as in \Cref{def:A-env}, with $l_0^+=\padL$, $l_0^-=(1-\rho)(d-D)-\nu(\rho d)$, and $\lambda=\epsb\padR$. Then, it holds that $K\le257/\rho$. With high probability, after the $K$ oblivious and $J$ mop-up iterations of \Cref{alg:main},
\begin{enumerate}[label=(\roman*)]
	\item\label{thm:reduction:i} the output variables satisfy the matching property,
	\item\label{thm:reduction:ii} all nodes of $L$ are matched,
\item\label{thm:reduction:iii} every node $x\in V$ has $|N_x\cap R|\le\padR\le1.02\rho d$~.
\end{enumerate}
\end{theorem}

The purpose of \eqref{eq:star} is to ensure that the reservoir is large enough for the oblivious and mop-up stages. The term involving $D$ accounts for the initial degree spread. The square-root term accounts for the initial sampling error and the accumulated errors in the oblivious stage. The final term is needed for the second part of the analysis of the mop-up stage, where we used very crude bounds in order to prove that every remaining live node of $L$ is matched.

\begin{proof}[Proof of \Cref{thm:reduction}]
We first derive a few estimates that will be used in both stages. Condition \eqref{eq:star} gives
\[
\rho d\ge10^4\tau^2,
\qquad D\le\rho d/64,
\qquad \sqrt d\ge9600\sqrt\tau~.
\]
For the last inequality, we use $\rho\le1/2$ and $\Lambda>1$. 

Recall that $\tau \geq 6\ln n > 1$, so $d \geq 9600^2$. Since $n>d$, also $n>9600^2$ and hence $\tau = (c+6)\ln n > 100$.
Observe further that
\[
\frac{\nu(\rho d)+1}{\rho d}
=\sqrt{\frac{3\tau}{\rho d}}+\frac{3\tau+1}{\rho d}
\le\sqrt{\frac3{10^4\tau}}+\frac{3\tau+1}{10^4\tau^2}
<\frac1{64}~.
\]

The reason for inspecting $\nu(\rho d)$ is that it is the sampling error present in the definitions of both $\padL$ and $\padR$. The additional unit covers rounding up the quantities. In particular,
\begin{equation}\label{eq:small}
	\begin{aligned}
		\nu(\rho d)+1 &\le \rho d/64 \\
		(1-\rho)d &\le \padL \le 1.02(1-\rho)d \\
		\rho d &\le \padR \le 1.02\,\rho d \\
		J &\le 1.92\tau+2~.
	\end{aligned}
\end{equation}

The bound on $\padL$ uses $\rho\le1-\rho$. For $J$, we use $\ln n\le\tau/6$ in its definition:
\[
J\le\frac{\ln n}{\ln(3/2)}+\frac32\tau+2
\le\left(\frac1{6\ln(3/2)}+\frac32\right)\tau+2
\le1.92\tau+2~.
\]

\paragraph{Step 1. (The oblivious stage)}
We verify the assumptions of \Cref{lem:A-env}, which are $\eps\le1/8$, $\padL\ge\tau/\eps$, $0<\lambda<l_0^+\le\padL$, and $W_0+N_A\le\lambda/4$.

The bounds above imply $\padL\ge\tau/\eps$ and $0<\lambda<l_0^+\le\padL$, since
\begin{align*}
	 \padL \geq (1-\rho)d \geq \rho d \geq 10^4 \tau^2 \geq \frac{\tau}{\eps}~,
\end{align*}
and
\begin{align*}
	\padL \geq (1-\rho)d \geq \rho d \geq \frac{\padR}{1.02} > \frac{\padR}{16} = \eps' \padR  = \lambda~.
\end{align*}

In order to prove the window width statement, observe that
\[
\frac{\padL}{\lambda}=16\frac{\padL}{\padR}
\le \frac{16.32(1-\rho)d}{\rho d}
\le\frac{32}{\rho}~.
\]

Substituting $\eps=1/8$ in the total-error bound gives
\begin{align*}
N_A &\le 26\sqrt{\frac{\padL\tau}{\eps}}
\left(2+\ln\frac{\padL}{\lambda}\right) \\
&\le26\sqrt{8\cdot1.02\,d\tau}\,\Lambda\\
&\le74.3\sqrt{d\tau}\,\Lambda~.
\end{align*}

The initial window width in \eqref{eq:W0} satisfies
\begin{align*}
W_0
&\le D+2\nu(\rho d)+1\\
&\le D+2\sqrt{3d\tau/2}+6\tau+1\\
&\le D+3\sqrt{d\tau} \\
&\le D+0.5\sqrt{d\tau}\,\Lambda~,
\end{align*}
where the third inequality uses $\sqrt d\ge9600\sqrt\tau$. Adding the two bounds together and applying the lemma assumption yields
\[
W_0+N_A
\le D+74.8\sqrt{d\tau}\,\Lambda
\le\frac{\rho d}{64}
\le\frac{\eps'\padR}{4}
=\frac{\lambda}{4}~,
\]
where $64\cdot74.8=4787.2<4800$. This is the required window width condition \eqref{eq:A-budget}. Having proven the assumptions of \Cref{lem:A-env}, we can now state that by \Cref{lem:split,thm:A}, conditioned on the initial split succeeding, every node has at most $\lambda$ live neighbors in $L$ after $K$ iterations, with failure probability $10nKe^{-\tau}$.

The iteration bound follows directly from applying \Cref{thm:A}, since in \Cref{lem:A-env} part~(a):
$$
K\le\frac{\padL}{\eps\lambda}+1 \leq \frac{32}{\eps\rho}+1 \leq \frac{256}{\rho}+1 \leq \frac{257}{\rho}~.
$$

\paragraph{Step 2. (The mop-up stage)}
We verify the assumptions of \Cref{lem:B-env}, which are $0<\epsb\le1/16$, $0\le l_0^+\le\min\{\epsb\padR,n\}$,  $3\padR/4\le b_0^-\le\padR$, and $N_B\le\padR/10$. From Step 1, we can take  $l_0^+=\lambda=\eps'\padR = \padR/16$. No node of $R$ has yet been matched, so the initial split still gives
\[
b_0^-=\rho(d-D)-\nu(\rho d) \geq (1-1/128-1/64)\rho d 
\ge0.97\rho d\ge3\padR/4~.
\]

We also have $b_0^-\le\padR$ trivially from the lower bound of the initial split, and
$$
l_0^+ = \frac{\padR}{16} \le \frac{1.02 d}{32} \le d \le n~.
$$

Substituting $l_0^+=\padR/16$ in $N_B$, and using $\tau>100$, gives
\begin{align*}
N_B = 76\sqrt{l_0^+\tau}+28\tau\lceil\log_{3/2}n\rceil
&=19\sqrt{\padR\tau}+28\tau\lceil\log_{3/2}n\rceil\\
&\le19\sqrt{\padR\tau}+13\tau^2 \\
&\le\padR/10~.
\end{align*}

The first inequality is due to 
\begin{align*}
	28 \lceil\log_{3/2}n\rceil \leq 28 \left( \frac{\ln n}{\ln(3/2)} + 1 \right) \leq 28 \left( \frac{\tau}{6\ln(3/2)} + 1 \right) \leq \tau \left( \frac{28}{6\ln(3/2)} + \frac{28}{\tau}\right) \leq 13\tau~.
\end{align*}

For the last inequality, divide by $\padR\ge \rho d \geq 10^4\tau^2$: 
\begin{align*}
	\frac{N_B}{\padR} &\leq 19\sqrt{\frac{\tau}{\padR}}+\frac{13 \tau^2}{\padR}
	\leq \frac{19}{\sqrt{10^4 \tau}}+\frac{13}{10^4} \leq \frac{1}{10} \quad\iff\quad N_B \leq \frac{\padR}{10}~,
\end{align*}
proving the assumptions of \Cref{lem:B-env}. The only remaining assumption of \Cref{thm:B}, in addition to the degree bounds given by \Cref{thm:A}, is that $N_C\le\padR/16$. This follows by
\[
N_C=318\tau J
\le318(1.92+2/\tau)\tau^2
\le \frac{10^4 \tau^2}{16}\le \frac{\padR}{16}~.
\]

Thus all assumptions of \Cref{lem:B-env,thm:B} hold. Every node of $L$ becomes matched, except with an additional failure probability $9nJe^{-\tau}$, proving (ii).

\paragraph{Step 3. (Correctness and total probability)}
The matching property (i) is always satisfied: during \Cref{alg:main}, a listener can only accept one proposal from a live node, and its confirmation reaches that proposer without collision. Both endpoints then set their outputs to each other and stop participating. The degree bound (iii) into $R$ follows from \Cref{lem:split} and \eqref{eq:small}.

The total failure probability is at most
\[
(2n+10nK+9nJ)e^{-\tau}~,
\]
where the first term is due to the initial split, the second term due to the oblivious stage, and the last term due to the mop-up stage. The theorem statement holds with high probability, since
\begin{align*}
	K &\le 257/\rho \le 257n \\
	J &\le 1.92\tau+2 \le 2\tau \le 2n~,
\end{align*}
and hence
\begin{equation*}
	(2n+10nK+9nJ)e^{-\tau} \leq  (3 \cdot 10n \cdot 257n) \cdot n^{-6} \cdot n^{-c} \leq n^{-c}~. \qedhere
\end{equation*}
\end{proof}

\subsection{The Finishing Stage}

All live nodes now belong to $R$. Although a node does not know which neighbors in $R$ are live, it knows the full set $N_v\cap R$ and the public bound $\padR$ on its size. The finishing algorithm samples from this set in the following manner. Every live node $u \in R$ independently becomes a proposer with probability $1/2$ and a listener otherwise. Each proposer $u$ samples a neighbor $w \in N_u \cap R$ padded with $\padR$, and proposes to $w$ if the sample is not $\bot$.

We state the analysis of this stage for any public set $U$, because we will also use it on the whole graph when the degree is small.

\begin{lemma}[Finishing stage]\label{lem:finish}
Let $U\subseteq V$ be public and let $\hat\Delta$ be a public integer upper bound on $\max_{x\in U}|N_x\cap U|$. Suppose the graph has partial outputs such that they satisfy the matching property and all live nodes are in $U$. Run the finishing iterations with $U$ in place of $R$ and padding $\hat\Delta$ in place of $\padR$. After $\lceil8\hat\Delta\tau\rceil$ iterations, the outputs form a maximal matching with failure probability at most $n^2e^{-\tau}$.
\end{lemma}
\begin{proof}
If $\hat\Delta=0$, the matching is already maximal. Suppose that $\hat\Delta\ge1$. The finishing iterations match nodes while preserving the matching property by definition.

Fix some live neighbors $u,v$ at the start of an iteration. The probability that $u$ becomes a proposer, $u$ proposes to $v$, $v$ becomes a listener, and there are no collisions at $v$ is at least 
\begin{align*}
	\frac12 \cdot \frac{1}{\hat\Delta} \cdot \frac12 \cdot  \left(1-\frac1{2\hat\Delta}\right)^{\hat\Delta-1}\ge \frac12 \cdot \frac{1}{\hat\Delta} \cdot \frac12 \cdot \frac12 = \frac{1}{8\hat\Delta}~,
\end{align*}
where we use Bernoulli's inequality and the fact that these choices are independent. Consequently,
\[
\p[u,v\text{ both remain live}\mid\text{history}]
\le1-\frac1{8\hat\Delta}~,
\]
since $u$ and $v$ could also become matched to other nodes, which can only reduce this probability. Applying the conditional bound in every iteration gives
\[
\p[u,v\text{ both remain live after all iterations}]
\le\left(1-\frac1{8\hat\Delta}\right)^{\lceil8\hat\Delta\tau\rceil}
\le e^{-\tau}~.
\]

A union bound over at most $n^2$ edges proves maximality with the stated probability.
\end{proof}

\subsection{Choosing the Sampling Probability \texorpdfstring{$\rho$}{rho}}

\begin{theorem}\label{thm:ncc}
A maximal matching of a graph with degrees in $[d-D,d]$ can be computed w.h.p.\ using shared randomness in
\[
O\big(D\log n+\sqrt d\log^{5/2}n+\log^3n\big)
\]
rounds of the restricted \ncc model.
\end{theorem}
\begin{proof}
First suppose that $\rho=1/2$ does not satisfy \eqref{eq:star}. In this case, $\Lambda=2+\ln64$ is a constant, so
\[
d=O(D+\sqrt{d\tau}+\tau^2)=O(D+\tau^2)~.
\]
The second equality holds because if $D+\tau^2>\sqrt{d\tau}$, we are done; otherwise $d=O(\sqrt{d\tau})$ implies $d=O(\tau^2)$. We run the finishing algorithm directly on $U=V$ with padding $d$. By \Cref{lem:finish}, this takes $O(d\tau)=O(D\log n+\log^3n)$ rounds and succeeds w.h.p., since $\tau=\Theta(\log n)$.

Otherwise, if $\rho=1/2$ satisfies \eqref{eq:star}, choose the smallest probability $\rho=2^{-r}\le1/2$ satisfying \eqref{eq:star}, and run \Cref{alg:main}. The left-hand side of \eqref{eq:star} increases with $\rho$, and its right-hand side decreases with $\rho$ due to $\Lambda$. Also, \eqref{eq:star} implies $\rho\ge4800/\sqrt d\ge2/n$, so this choice of $\rho$ belongs to the range in \Cref{thm:reduction}.

By minimality, \eqref{eq:star} fails for $\rho/2$. Replacing $\rho$ with $\rho/2$ in \eqref{eq:star} adds only $\ln2$ to $\Lambda$, and $\rho\ge1/n$ gives $\Lambda=O(\log n)$. Therefore, by \Cref{thm:reduction},
\[
\padR\le1.02\rho d
=O\big(D+\sqrt{d\tau}\log n+\tau^2\big)~,
\]
and all live nodes belong to $R$ after the first two stages. Applying \Cref{lem:finish} with $U=R$ and $\hat\Delta=\padR$ then makes the overall matching maximal.

Since every iteration consists of two communication rounds, the first two stages take
\[
2(K+J)=O(1/\rho+\log n + \tau)=O(\sqrt d+\log n)
\]
rounds. The finishing stage takes
\begin{align*}
O(\padR\tau)
&=O\big(D\tau+\sqrt d\,\tau^{3/2}\log n+\tau^3\big)\\
&=O\big(D\log n+\sqrt d\log^{5/2}n+\log^3n\big)~.
\end{align*}

This dominates the cost of the first two stages. The failure probability of \Cref{thm:reduction} already takes into account the failure of the initial split, so what is left is to add the failure probability $n^2e^{-\tau}$ of the finishing stage \Cref{lem:finish}. This gives the failure probability of at most 
\begin{equation*}
	(2n+10nK+9nJ+n^2)e^{-\tau} \leq  (4 \cdot 10n \cdot 257n) e^{-\tau} \leq n^{-c}~. \qedhere
\end{equation*}
\end{proof}

\paragraph{Nearly regular inputs.}
The degree spread $D$ is accounted for through the initial width \eqref{eq:W0}. The later analysis only adds the concentration errors to that width. Thus, when $D=O(\sqrt{d}\log^{3/2} n)$, the round complexity is asymptotically equal to the round complexity on regular graphs. If $D$ is larger, the runtime increases linearly with $D$.

\paragraph{Computing the degree bounds.}
If $d$ and $D$ are not given, they can be aggregated and distributed to all nodes in $O(\log^2 n)$ rounds, which is negligible compared to the runtime of \Cref{alg:main}. A further reduction to $O(\log n)$ rounds is possible, but unnecessary.

We use the binary tree construction of \Cref{lem:seed} to aggregate the maximum and minimum degrees at the root, and then broadcast their values to everyone in the binary tree. Both maximum and minimum degrees can be encoded in $O(\log n)$ bits, and initially every node only knows its degree. At each level of the binary tree, children send their current estimates for the maximum and minimum degrees, which are $O(\log n)$-bit values, to their parents, one bit at a time, with separate time slots for the two children. A parent combines their values with its own and forwards the new estimates to its parent. There are $O(\log n)$ levels, and processing each level takes $O(\log n)$ rounds, so this takes $O(\log^2n)$ rounds in total. Broadcasting the maximum and minimum degrees aggregated to the root takes another $O(\log^2n)$ rounds.

\paragraph{No shared randomness.}

The initial split is the only part of the algorithm that utilizes shared randomness. It is used to determine, for all neighbors, whether they are in $L$ or $R$. \Cref{cor:private-randomness} removes the shared-randomness assumption by distributing a suitable $O(\log n)$-bit string in $O(\log^2 n)$ rounds. Doing this increases the failure probability and round complexity of \Cref{thm:ncc}, but not in an asymptotically significant way. 

\section{Adaptation to the \texorpdfstring{$k$}{k}-Machine Model}\label{sec:kmachine}

In the $k$-machine model, all nodes are assigned independently and uniformly at random to one of $k$ machines. The home machine of a node $u$ knows $u$'s neighbors and their home machines, and outputs $u$'s potential matching partner. Each pair of machines has a link carrying $\Theta(\operatorname{polylog} n)$ bits per round, and all links can be used in parallel. We assume $2\le k\le n$, since otherwise everything can be solved locally.

In our \ncc algorithm, a node makes one attempt per round to find a live listener. In the $k$-machine model, a proposer can query several neighbors in parallel within the same round, constrained only by the link load between machines. We choose the query probability so that a proposer finds a live listener with constant probability while each node receives at most one query in expectation. Doing this optimization for the oblivious stage of the \ncc algorithm lets us reach the degree required for the mop-up stage, in $O(\log n)$ iterations.

\begin{theorem}\label{thm:kmachine}
	A maximal matching of a graph with degrees in $[d-D,d]$ can be computed w.h.p.\ using private randomness in
	\[
	\widetilde O\!\left(\left(1+\frac{D^2}{d}\right)\frac{n}{k^2}+1\right)
	\]
	rounds in the $k$-machine model. In particular, when $D=\widetilde O(\sqrt d)$, the bound is $\widetilde O(n/k^2+1)$.
\end{theorem}

\begin{proof}
	Similarly to the \ncc algorithm, we split the vertices into a working set $L$ and a reservoir $R$. The algorithm first matches pairs inside $L$, then uses $R$ to match every vertex still live in $L$. Finally, every remaining live edge has both endpoints in $R$. The machines can finish by matching nodes only on $G[R]$.
	
	In the initial split, each node joins the reservoir $R$ with probability $\rho$, so the expected number of neighbors in $R$ is therefore at most $\rho d$. We don't want the reservoir to be too large, so hence we choose the smallest $\rho\in\{2^{-1},2^{-2},\ldots\}$ satisfying
	\begin{equation}\label{eq:star-M}
		\rho d\ge C\big(D+\sqrt{d\tau}\log n+\tau^2\big)~,
	\end{equation}
	for a sufficiently large constant $C$. Note that this is slightly different to the bound in \Cref{thm:reduction}, since in $k$-machine, we can handle a slightly larger reservoir. If no such probability exists, set $\rho=1$ and run only the finishing stage on $R=V$. In either case $\rho/2$ does not satisfy \eqref{eq:star-M}, so $\rho d=\widetilde O(D+\sqrt d)$. Set $\eps=1/8$ and $\epsb=1/16$ as in \Cref{thm:reduction}.

	\paragraph{Reducing the live degree.}
	Suppose $\rho\le1/2$. Use the split into $L$ and $R$ and the padding values from \eqref{eq:padding}, with target $\lambda=\padR/16$. Similarly to \Cref{cor:private-randomness}, the split can be done using private randomness by a trivial implementation of seed distribution (\Cref{lem:seed}) in the $k$-machine model. This takes $\poly \log n$ rounds, which fits within our round bound.  Condition on the split bounds of \Cref{lem:split}. Since \eqref{eq:star-M} gives $\rho\ge 1/n$, it implies \eqref{eq:star} for large enough $C$. Thus \eqref{eq:small} gives $\padL\le2d$ and $\rho d\le\padR\le1.02\rho d$.

	Let $[a,H]$ be the current public window for the number of live neighbors in $L$ of every node. Initially $a=(1-\rho)(d-D)-\nu(\rho d)$ and $H=\padL$, from \Cref{lem:split}. While $H>\lambda$, each live node in $L$ independently becomes a proposer with probability $\eps$ and a listener otherwise. A proposer queries each neighbor in $L$ independently with probability $q=1/H$. Only live listeners answer, and they answer every query. Out of all of the answers a proposer receives (if any), it chooses one respondent uniformly and proposes to it. A listener confirms a match only when it receives exactly one proposal. Each confirmed pair joins the matching.

	Conditional on the roles, a proposer with $h$ live listener neighbors finds at least one with probability $1-(1-q)^h$. By symmetry, it selects each with probability
	\begin{equation} 
		\phi(h)=\frac{1-(1-q)^h}{h}~. \label{eq:newphi}
	\end{equation}
	The selections (of which listener to propose to) of distinct proposers are independent. The numerator (which is equal to $h\phi(h)$) is non-decreasing and at most 1. On the other hand $\phi(h)$ is non-increasing. Together, this satisfies \eqref{eq:uniform}, so using \eqref{eq:newphi} enables us to use the $\phi$-uniform single-iteration bound of \Cref{lem:A-step} whenever its window assumptions hold.

	Let us show how we apply the single-iteration lemma (\Cref{lem:A-step}). We choose an upper bound on the error $\nu_P$ from \Cref{lem:A-step}. In each iteration we will verify that \(H\le 2d\) and \(h^-\ge 1\). Since \(\phi\) is non-increasing, \(\phi(h^-)\le\phi(1)=q=1/H\), so \(\psi=H\phi(h^-)\le 1\). The error bound from the single-iteration lemma therefore satisfies
	\[
	\nu_P=13\sqrt{\varepsilon\psi H\tau}+23\tau
	\;\le\;13\sqrt{2\varepsilon d\tau}+23\tau
	\;\eqqcolon\;\bar\nu~.
	\]
	
	Using \(\bar\nu\) in the window update enlarges the interval, so it preserves the lemma’s probability guarantee. With $\kappa$ computed from $[a,H]$ as in \Cref{lem:A-step}, the machines update the window by
	\[
	a'=a(1-\kappa H)-\bar\nu,\qquad H'=H(1-\kappa a)+\bar\nu~,
	\]
	so the width increases by exactly $2\bar\nu$, as in \Cref{lem:A-step}. Set $T=\lceil40\ln(2n)\rceil$, which will be our goal for the iteration count. By \eqref{eq:W0} the initial width is $W_0\le D+2\nu(\rho d)+1$. Hence,
	\[
	    W_0+2T\bar\nu=O\big(D+\sqrt{d\tau}\log n+\tau^2\big)
	    \le \rho d/64\le \padR/64 \le\lambda/4
	\]
	for sufficiently large $C$. In particular, as long as $H>\lambda$ and fewer than $T$ iterations have elapsed, $a\ge3H/4$ and 
	$$\eps a \ge 3\lambda/32 = 3\padR/512 \ge 3\rho d /512 \ge 3C\tau^2/512 \ge 130\tau~,$$ 
	which we need to reapply \Cref{lem:A-step}. Consider one of the first $T$ iterations with $H>\lambda$. Assume inductively that $H\le 2d$, as holds initially since $H=\padL$. We have shown that $a\ge 3H/4$ and $\eps a\ge 130\tau$. Under these conditions, the role bounds in Step~1 of the proof of \Cref{lem:A-step} give $g^-\ge 1$ and $1\le h^-\le h^+\le H$. This verifies the conditions used above to bound $\nu_P$ by $\bar\nu$.

	We now show that $H$ decreases by a constant factor. For every $h\in[h^-,h^+]$, monotonicity of $\phi$ gives $\phi(h)\le\phi(1)=1/H$ and
	\[
	\phi(h)\ge\phi(H)=\frac{1-(1-1/H)^H}{H}
	\ge\frac{1-e^{-1}}{H}\ge\frac{1}{2H}~.
	\]
	
	By Bernoulli's inequality and the bound of $g^+ \leq 3H/20$ from Step 1 of \Cref{lem:A-step}, both collision factors in $X$ and $Y$ are at least
	\[
	(1-\phi(h^-))^{g^+}\ge 1-g^+\phi(h^-)\ge 1 - 3H/20 \cdot 1/H \geq 3 /4~.
	\]
	
	Thus $3/(8H)\le X,Y\le 1/H$. Substituting these bounds into $\kappa=\eps(1-\eps)(X+Y)$ and using $a\ge 3H/4$ and $\eps=1/8$ gives
	\begin{align*}
		\kappa a &\ge 1/8 \cdot 7/8 \cdot  6/(8H) \cdot 3H/4 \geq 1/20 \\
		\kappa H &\le 2/H \cdot  H \cdot \eps \le 2\eps < 1~.
	\end{align*}
	
	From the width bound $W_0+2T\bar\nu\le\lambda/4$ we get $\bar\nu\le\lambda/(8T)\le H/40$. Hence
	\[
	0<H'=H(1-\kappa a)+\bar\nu
	\le H(1-1/20)+H/40=(39/40)H~.
	\]

	In particular, $H'\le H \le 2d$, which closes the induction. If the stage runs for $T$ iterations, its final upper endpoint is at most
	$$
	2d(39/40)^T\le 2d e^{-T/40}\le d/n<1\le\lambda~.
	$$
	
	In other words, we reach $H\le\lambda$ within $T$ iterations. Suppose the current window contains the live degree $l_x$ of every node $x$. Since $\kappa a\le\kappa H<1$, we may substitute $a$ for $l_x$ in the
	lower bound of \eqref{eq:A-step} and $H$ for $l_x$ in its upper bound.
	Together with $\nu_P\le\bar\nu$, this gives $a'\le l'_x\le H'$ for every
	node $x$ with failure probability at most $10ne^{-\tau}$, conditional on the initial split bounds.
	
	A union bound over these iterations shows that every node has at most $\lambda$ live neighbors in $L$ upon termination, with failure probability at most $10nTe^{-\tau}$, conditional on the initial split bounds.
	
	Every node now has at most $\lambda$ live neighbors in $L$. Since all
	nodes of $R$ are still live, \Cref{lem:split} gives at least
	$\rho(d-D)-\nu(\rho d)$ live reservoir neighbors per node. Our choice
	of $\rho$ satisfies \eqref{eq:star}, so
	the calculations in Step~2 of the proof of \Cref{thm:reduction} show that \Cref{thm:B} applies with these degree bounds. Hence, performing $J=O(\log n)$ mop-up iterations matches all remaining live nodes of $L$ w.h.p.

\paragraph{Routing the queries and proposals.}

We have shown that \(O(\log n)\) iterations suffice so far. However, a single iteration may require multiple communication rounds in the $k$-machine model, since many queries may need to cross the same machine link. Now we need to bound the machine rounds.

Define a simple graph $F$ on the original $n$ vertices. Place an edge $\{u,v\}$ in $F$ if $u$ queries $v$ and/or $v$ queries $u$ in this step. Let $m$ be the number of edges in $F$, and let $\Delta$ be the largest number of distinct vertices that any one vertex communicates with during this step. This graph is independent of the vertex partition into machines. By \Cref{lem:load}, every machine link carries w.h.p.\ at most
\begin{equation}\label{eq:machine-load}
    \widetilde O\!\left(m/k^2+\Delta/k+1\right)
\end{equation}
edges of $F$. Alternatively, this can be viewed as the round bound for $k$-machine to allow one message to pass through every graph edge.

Fix an iteration that corresponds to the oblivious stage, and condition on the preceding matching history and the current roles. Every node has at most $H$ live neighbors in $L$, each querying it independently with probability at most $1/H$. Hence, the expected number of incoming queries is at most one. A sender makes at most $d/H$ queries in expectation. By \Cref{lem:dev} and a union bound, every node receives $O(\tau)$ queries and sends $O(d/H+\tau)$ w.h.p. Thus $m=O(n\tau)$ and $\Delta=O(d/\lambda+\tau)=\widetilde O(\sqrt n)$ by \eqref{eq:star-M}. The answers, proposals, and confirmations all use at most the same edges. Since $\sqrt n/k\le(n/k^2+1)/2$, \eqref{eq:machine-load} gives $\widetilde O(n/k^2+1)$ messages that need to cross a link in one iteration. Hence, that is also the number of $k$-machine rounds a single iteration takes. 

In each mop-up iteration there are at most $n$ proposals. Every node has at most $\lambda$ live neighbors in $L$, so it receives at most $\lambda/\padR\le1$ proposals in expectation and $O(\tau)$ w.h.p. The same routing bound covers all $J$ iterations.

\paragraph{Finishing on the reservoir.}
All remaining live nodes belong to $R$, either because of finishing the mop-up stage or because no $\rho$ satisfied \Cref{eq:star-M} and we set $\rho=1$ and $R=V$. Thus every edge whose endpoints are both live lies in $G[R]$. Each node of $R$ first tells its neighbors in $R$ whether it is live or not. The machines then run the maximal matching algorithm of Israeli and Itai~\cite{israeli1986fast} on the subgraph induced by the live nodes. Once this subgraph has no remaining live edge, we are done. It remains to bound the cost of communicating along the edges of $G[R]$. 

By \Cref{lem:split}, after the initial split, every node has at most $\padR$ neighbors in $R$. Observe that this implies 
$$
|R| \leq \frac{n\padR}{d-D}~,
$$
since every node in $R$ has degree at least $d-D >0$ and is hence over-counted by that much. Since \eqref{eq:star-M} gives $d-D\ge d/2$ when $\rho \leq 1/2$ and \Cref{eq:small} gives $\padR = O(\rho d)$, we obtain $|R|=O(\rho n)$. For $\rho=1$, the bounds $|R|\le \rho n$ and $\Delta_R\le \rho d$ hold directly.

We can now bound the two quantities in the link-load estimate. Recall that by \Cref{lem:load}, every machine link carries w.h.p.\ at most
\begin{equation*}
	\widetilde O\!\left(m/k^2+\Delta/k+1\right)
\end{equation*}
edges of the graph. In our case, since the reservoir has $O(\rho n)$ nodes, each with $\padR = O(\rho d)$ neighbors in $R$, it holds that $m=|E(G[R])|=O(\rho^2nd)$. Also, it holds that
$\Delta_R=O(\rho d)=O(\sqrt{\rho^2d^2}) = O(\sqrt{\rho^2d n})= O(\sqrt{m})$ since $d\le n$. Let $x=\sqrt{m}/k$. Since $(x-1)^2\geq 0$, expanding gives
\begin{equation}\label{eq:squared}
	x^2+1\geq 2x \quad \Rightarrow \quad 2\sqrt{m}/k \leq m/k^2 + 1~,
\end{equation}
implying that \eqref{eq:machine-load} simplifies to
\begin{equation}\label{eq:simplify}
	\widetilde O\!\left(m/k^2+\Delta_R/k+1\right) = \widetilde O\!\left(m/k^2+1\right)~.
\end{equation}

Observe that
\begin{align*}
	\rho^2nd =\frac{n}{d}(\rho d)^2
	=\widetilde O\!\left(\frac{n}{d}(D+\sqrt d)^2\right)
	&=\widetilde O\!\left(\frac{n}{d}(D^2+ 2D\sqrt d + d)\right) \\
	&=\widetilde O\!\left(n\left(\frac{D^2}{d}+ \frac{2D}{\sqrt d} + 1\right)\right)~,
\end{align*}
which by \Cref{eq:squared} simplifies to
$$
\widetilde O\!\left(n\left(1+\frac{D^2}{d}\right)\right)~.
$$

Since $m=O(\rho^2nd)$, \Cref{eq:simplify} becomes
$$
\widetilde O\!\left(\left(1+\frac{D^2}{d}\right) \frac{n}{k^2}+1\right)~.
$$

Each iteration of the finishing stage uses only a constant number of $O(\log n)$-bit messages per edge in each direction. Hence, the above is the round bound for $k$-machine to simulate one iteration of the finishing stage. The initial exchange of live status in order to form $G[R]$ fits the same bound. The maximal matching algorithm of Israeli and Itai~\cite{israeli1986fast} that is run during the finishing stage takes $O(\log n)$ iterations: in each iteration, the expected number of remaining edges drops by a constant factor conditional on the current graph, so $O(\log n)$ iterations suffice w.h.p. Hence, the finishing stage takes 
$$
\widetilde O\!\left(\left(1+\frac{D^2}{d}\right) \frac{n}{k^2}+1\right)
$$
rounds. Throughout the algorithm, the graph nodes make their choices independently of the assignment to machines. The machines reserve the round budget given by the link-load bound for each iteration and count an overflow as a failure. A union bound over the split, the matching iterations, and the routing events gives the stated high-probability guarantee.
\end{proof}

\section*{AI Methodology}

The ideas and techniques behind the result were developed entirely by the authors, without the use of AI tools. The initial draft was created with back-and-forth correspondence with GPT-6 Astra. The draft was then rewritten and simplified by the authors, almost entirely. The authors take full responsibility for the content and the correctness of this manuscript.

\newpage
\appendix

\section{Shared Randomness}\label{sec:seed}

We first show how one node can distribute a bit string in the restricted \ncc model. Then, we discuss how many bits are needed to describe the initial split.

\begin{lemma}[Seed distribution]\label{lem:seed}
Node $1$ can make a string of $s$ bits known to all nodes within $2s\lceil\log_2n\rceil$ rounds, while only using empty messages. 
\end{lemma}
\begin{proof}
	Construct a binary tree on identifiers $1,\ldots,n$ in which the children of $x$ are $2x$ and $2x+1$, when these identifiers exist, resulting in depth at most $\lceil \log_2 n \rceil$. Note that these are communication links in the clique and not the input edges. Node 1 sends the $s$-bit string one bit at a time, first to its left-hand child and then to its right-hand child. An empty message represents $1$, and silence in a scheduled receiving round represents $0$. This takes $2s$ rounds. The children repeat this in parallel, one tree level at a time, resulting in $2s\lceil\log_2n\rceil$ rounds until all nodes learn the $s$-bit string. 
\end{proof}

Let us first restate Lemma~1 of~\cite{becker2021randomness}, which essentially says that $O(\log n)$ public random bits suffice for any broadcast congested clique algorithm.

\begin{lemma}[ \cite{becker2021randomness}, Lemma~1]\label{lem:randomness-reduction}
Let $\epsilon,\delta>0$ be such that $\epsilon<1/3$, and let $f$ be a function $f\colon\mathcal{G}_n\to\{0,1\}$, where $\mathcal{G}_n$ is the set of all graphs of size $n$. Suppose that there exists an $R$-round $\epsilon$-error public coin algorithm $\mathcal{P}$ computing $f$ in the broadcast congested clique model with bandwidth $b$. Then, there exists an $R$-round $(\epsilon+\delta)$-error public coins algorithm $\mathcal{P}'$ computing $f$ in the broadcast congested clique model with bandwidth $b$ that uses $O(\log n+\log\delta^{-1})$ public random bits.
\end{lemma}

We apply the sampling argument in the proof of \Cref{lem:randomness-reduction} with failure defined as violation of any degree inequality of the initial split in \Cref{lem:split}. While both algorithms $\mathcal{P}$ and $\mathcal{P}'$ use public randomness, the key point is that $\mathcal{P}'$ only needs roughly $O(\log n)$ bits, which we can generate using private randomness at one node, which broadcasts them to all other nodes to use. Since we use shared randomness only for the initial split, which does not require any communication, we can use the above lemma in our setting. The proof of \Cref{lem:randomness-reduction} does not utilize the stronger communication bandwidth of the broadcast congested clique model compared to our strictly weaker restricted \ncc model.

At a high level, their proof shows that there exists a list of $M=O(n^2/\delta^2)$ complete random strings produced by $\mathcal{P}$. Executing $\mathcal{P}$ using one of these choices, selected uniformly at random, for any allowed input graph, fails with probability at most $\epsilon+\delta$. Every node can compute the same list locally using the public parameters and a common exhaustive-search order, independently of the actual input graph. Hence, the only shared randomness needed is the index of the element in the list. This shared randomness is of size $O(\log M)=O(\log n+\log\delta^{-1})$ bits.

\begin{corollary}[Private randomness]\label{cor:private-randomness}
\Cref{thm:ncc} holds using only private randomness.
\end{corollary}
\begin{proof}
	If the finishing stage is run directly on $V$, the algorithm already uses only private randomness. Otherwise, consider the initial split.
	
	Using the terminology of \Cref{lem:randomness-reduction}, the initial split has failure probability at most $\epsilon \coloneqq 2ne^{-\tau}$. Choosing $\delta \coloneqq \epsilon$ and applying the reduction of \Cref{lem:randomness-reduction}, our initial split requires only $O(\log n+\log\delta^{-1})=O(\log n)$ shared random bits, and fails with probability at most $4ne^{-\tau}$. This changes the failure probability calculation of \Cref{thm:ncc} to
	\begin{equation*}
		(4n+10nK+9nJ+n^2)e^{-\tau}
		\le (4\cdot10n\cdot257n)e^{-\tau}
		\le n^{-c}~.
	\end{equation*}
	The required shared random bits can actually be generated by Node 1 and distributed to all other nodes in $O(\log^2 n)$ rounds using \Cref{lem:seed}. Adding this to the total runtime does not affect the claimed round complexity of \Cref{thm:ncc}. 
\end{proof}

\section{Link Load} \label{sec:linkload}

We show how many edges cross a machine link w.h.p. in the $k$-machine model.

\begin{lemma}[Link load]\label{lem:load}
	Let $G$ be a simple graph with $n$ nodes, $m$ edges and maximum degree $\Delta$. Assign each node independently and uniformly to one of the $k$ machines. For $i\ne j$, let $X_{ij}$ count the edges of $G$ with one endpoint on machine $i$ and the other on machine $j$. With failure probability at most $3nk^2e^{-\tau}$, every pair of distinct machines satisfies
	\[
	X_{ij}=O\!\left(\frac{m}{k^2}+\frac{\Delta\tau}{k}+\tau^2\right).
	\]
\end{lemma}
\begin{proof}
	If $Y$ is a sum of independent variables in $[0,D]$, then
	\begin{equation}\label{eq:weighted-load}
		\p[Y>2\E[Y]+5D\tau]\le e^{-\tau}~.
	\end{equation}
	
	For $D=0$, this is immediate. For $D>0$, consider a summand $Z \in [0,D]$ of $Y$, so that $0 \le Z/D \le 1$. The inequality $e^z\le1+(e-1)z$ for $0\le z\le1$ gives
	\begin{align*}
		e^{Z/D} \le 1+(e-1) Z/D \quad \Rightarrow \quad \E[e^{Z/D}] &\le 1+\frac{(e-1)}{D} \E[Z] \\
		&\leq \exp \left( \frac{(e-1)}{D} \E[Z] \right)~,
	\end{align*}
	by inequality $1+x \leq e^x$. Since the above holds for every summand $Z$, for their sum $Y$, it holds that
	$$
	\E[e^{Y/D}] \leq \exp \left( \frac{(e-1)}{D} \E[Y] \right)~.
	$$
	
	In \eqref{eq:weighted-load}, we want to bound the probability that $Y$ exceeds a threshold $t$, which is equivalent to $e^{Y/D}$ exceeding $e^{t/D}$. Markov's inequality then bounds this probability by
	\begin{align*}
		\frac{\E[e^{Y/D}]}{e^{t/D}} \leq \frac{\exp ( (e-1)\E[Y]/D )}{\exp (2\E[Y]/D + 5\tau)} \leq e^{-\tau}~.
	\end{align*}
	
	Let $A_j$ be the set of nodes on machine $j$. Its degree sum is $S_j=\sum_{v\in A_j}\deg(v)$. Each node lands on machine $j$ independently with probability $1/k$, so 
	$$
	\E[S_j] = \sum_{v \in V} \frac{\deg(v)}{k} = 2m/k~,
	$$
	and also, each node contributes to the sum by at most $\Delta$. By \eqref{eq:weighted-load}, except with probability $e^{-\tau}$,
	\[
	S_j\le 4m/k+5\Delta\tau.
	\]
	
	For each node $u$, let $c_u$ count its neighbors that belong to $A_j$, i.e., are on machine $j$. This is a sum of $0$--$1$ values with mean $\deg(u)/k\le\Delta/k$. Applying \eqref{eq:weighted-load} with $D=1$ and taking a union bound over $u$, we have $c_u\le c_{\max} \coloneqq 2\Delta/k+5\tau$ for all nodes with failure probability $ne^{-\tau}$.
	
	Fix an $A_j$ satisfying both bounds. Each node $u\notin A_j$ is hosted on machine $i$ independently with conditional probability $1/(k-1)$. Counting each crossing graph edge between $i$ and $j$ gives
	\[
	X_{ij}=\sum_{u\notin A_j} c_u I[u\text{ is hosted on }i]~.
	\]
	
	The individual summands are at most $c_{\max}$, and $\sum_{u\notin A_j}c_u\le S_j$ because each edge from outside $A_j$ contributes one to the degree sum on $A_j$. Hence, the conditional expectation $\E[X_{ij}]$ is at most $S_j/(k-1)$. We apply \eqref{eq:weighted-load} to $X_{ij}$, yielding 
	\begin{align*}
		X_{ij} &\leq 2S_j/(k-1)+5c_{\max}\tau \\
		&\leq 8m/(k(k-1))+10\tau \Delta/(k-1) + 10\tau\Delta/k+25\tau^2 \\
		&= O\left(\frac{m}{k^2} + \frac{\Delta \tau}{k} + \tau^2\right)~,
	\end{align*}
	with failure probability at most $(n+2)e^{-\tau}$. Taking a union bound over all, at most $k^2$, links gives the claimed maximum failure probability of $3nk^2e^{-\tau}$.
\end{proof}

\clearpage
\bibliographystyle{alphaurl}
\bibliography{ref-ncc}
\end{document}